\documentclass[sigconf, nonacm, screen]{acmart}

\usepackage{arydshln}
\usepackage{enumitem}
\usepackage{algorithm}
\usepackage{algpseudocode}
\usepackage{booktabs}
\usepackage{multirow}
\usepackage{xcolor}
\usepackage{colortbl}

\definecolor{paleblue}{RGB}{70,130,180}
\definecolor{softred}{RGB}{205,92,92}

\newcommand{\tinysetminus}{{\scriptscriptstyle\setminus}}

\begin{document}

\title[Continuous Cardinality Estimation for Temporal Kernels]{Many Cardinalities, One Sketch: \\ Continuous Estimation for Temporal Kernels}

\author{Alberto Ferreira}
\authornote{These authors contributed equally to this research.}
\email{alberto.ferreira@feedzai.com}
\affiliation{%
  \institution{Feedzai}
  \city{Lisbon}
  \country{Portugal}
}

\author{Augusto Peres}
\authornotemark[1]
\email{augusto.peres@feedzai.com}
\orcid{0009-0003-3075-3214}
\affiliation{%
  \institution{Feedzai}
  \city{Lisbon}
  \country{Portugal}
}

\author{Iker Perez}
\authornotemark[1]
\email{iker.perez@feedzai.com}
\orcid{0000-0001-9400-4229}
\affiliation{%
  \institution{Feedzai}
  \city{London}
  \country{UK}
}

\author{Guilherme Jardim}
\email{guilherme.jardim@feedzai.com}
\orcid{0000-0001-8277-4218}
\affiliation{%
  \institution{Feedzai}
  \city{Lisbon}
  \country{Portugal}
}

\author{Ana Sofia Gomes}
\email{sofia.gomes@feedzai.com}
\orcid{0000-0002-9526-0977}
\affiliation{%
  \institution{Feedzai}
  \city{Lisbon}
  \country{Portugal}
}

\author{Hugo Ferreira}
\email{hugo.ferreira@feedzai.com}
\orcid{0000-0001-8210-2112}
\affiliation{%
  \institution{Feedzai}
  \city{Lisbon}
  \country{Portugal}
}

\author{Pedro Bizarro}
\email{pedro.bizarro@feedzai.com}
\orcid{0000-0001-5281-1970}
\affiliation{%
  \institution{Feedzai}
  \city{Lisbon}
  \country{Portugal}
}

\renewcommand{\shortauthors}{Ferreira et al.}

\begin{abstract}
Real-time stream processing demands tracking the distinct cardinality of events across complex, time-weighted profiles, including sliding windows. However, standard approximate query processing methods for cardinality estimation cannot natively expire historical data, forcing systems to rely on orchestrated workarounds. These include retaining dense arrays of explicit timestamps, deploying background sweeping threads, or maintaining redundant parallel sketches to answer temporal queries. In this paper, we introduce a continuous streaming priority sketch capable of natively tracking distinct cardinality over a broad class of temporal kernels. 
Unlike prior models, we achieve bounded temporal estimations by decoupling the data structure’s internal orchestration from the target aggregation: distinct items are projected into a hash-coordinated priority space driven by an exponentially decayed base measure. This yields a unified state that evaluates temporal kernel profiles via a single Horvitz-Thompson estimator.
To ensure hardware efficiency, we integrate stochastic quantization with logarithmic spacing guarantees, compressing temporal dynamics into a fractional state with minimal overhead. By eliminating explicit timestamps, pointer-chasing, and asynchronous sweepers, our data structure delivers state-of-the-art throughput and memory footprint, with bounded error guarantees. Empirical evaluations across dense, sparse and volatile arrival regimes demonstrate significantly higher throughput and lower memory consumption than popular baselines, even on the restricted subset of temporal queries they natively support.
\end{abstract}





\maketitle

\section{Introduction}
\label{sec:introduction}

In data-intensive engineering, extracting continuous statistical aggregates (e.g. count, sum, avg, count distinct, top-k) from large event streams is critical for downstream applications, including machine learning workflows, network monitoring, and cybersecurity~\cite{dal2014learned, le2004machine, wong2024training, peres2026decouplinginferencestateupdates}. However, executing complex stateful operations is challenging when exact results are required. 
A canonical challenge is tracking the distinct cardinality of a stream for systems processing billions of network packets, web logs, or financial transactions~\cite{babcock2002models, estan2003bitmap}, where exact computation requires retaining enough state to remember elements. Thus, streaming engines rely on \textit{sketching} techniques: compact, probabilistic data structures that trade a controlled margin of accuracy for significant reductions in space and time complexity~\cite{cormode2005improved, flajolet2007hyperloglog, dasgupta2016framework}.

The core problem of static cardinality estimation is considered largely solved, with foundational literature establishing theoretical limits~\cite{flajolet2007hyperloglog, 10.1007/3-540-45726-7_1}. However, modern applications often require time-bound queries. Users naturally ask: \textit{How many unique IPs scanned our subnet in the last 10 minutes?} or \textit{How many distinct users clicked this ad, weighted by recency?}
This necessitates cardinality estimation over hard sliding windows or temporally weighted constraints, such as exponential decays~\cite{verwiebe2023survey, perez2023locally}. This is a notoriously difficult problem~\cite{datar2002maintaining, gemulla2008sampling}, because modifying standard sketches to expire or drop old data fundamentally conflicts with the idempotence required to correctly ignore stream duplicates.

Hence, temporal cardinality estimation is governed by heavily orchestrated, query-specific workarounds. Implementations building over popular repositories, such as \textit{Apache DataSketches}~\cite{apachedatasketches}, commonly bypass the mathematical complexity by architecturally splitting streams into time-bucketed sketches merged at query time~\cite{li2005no}. Alternatively, sketches retain dense arrays of explicit timestamps~\cite{dasgupta2016framework}, or orchestrate complex background sweeps to age memory~\cite{chen2021out, cornacchia2022staggered}, which introduce severe penalties in memory footprint, concurrency overhead, and infrastructure bloat.

\begin{figure*}[t]
  \centering
  \includegraphics[width=\textwidth]{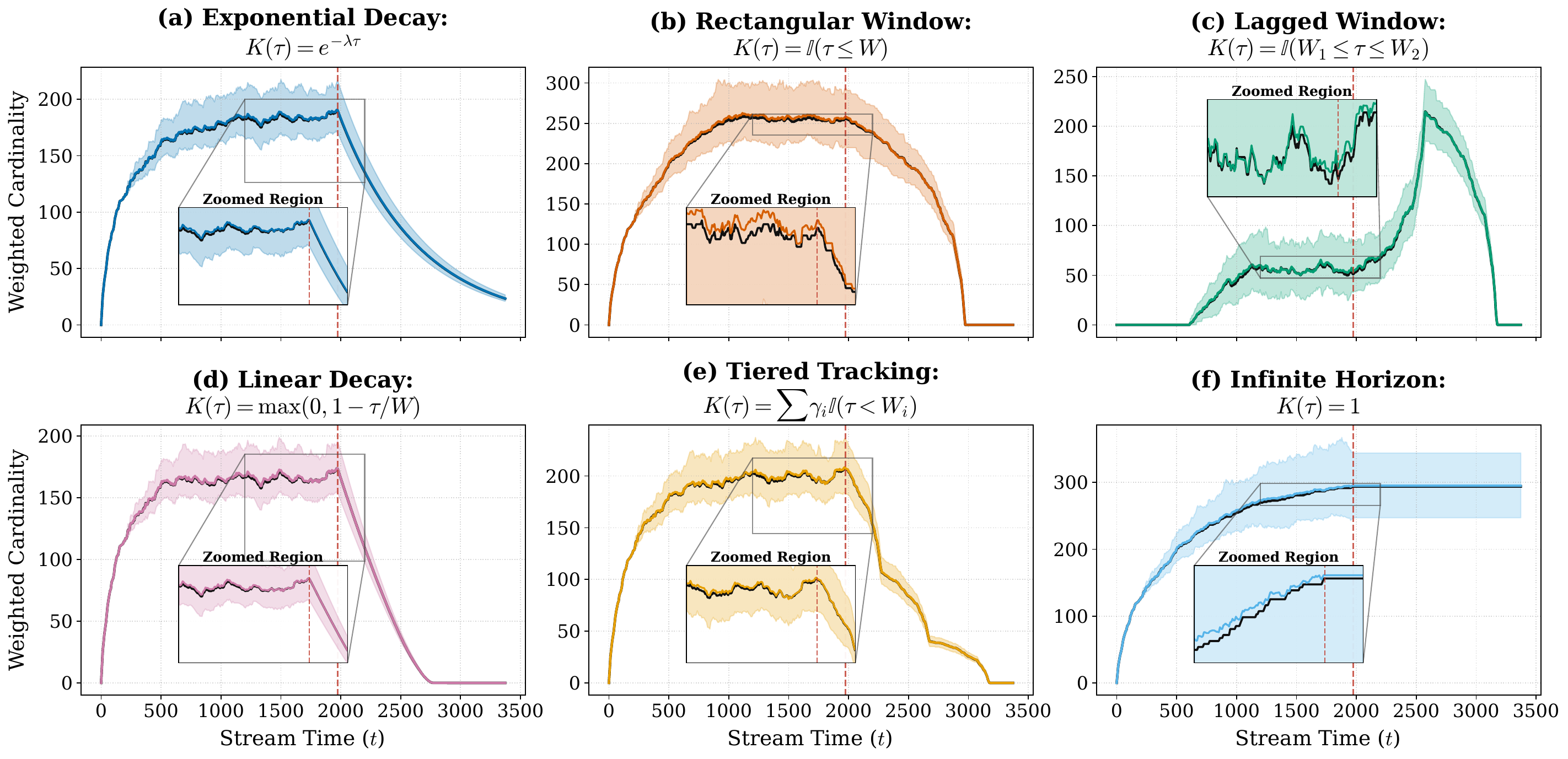}
  \caption{Continuous cardinality estimation over six tail-compatible kernels, for a Poisson arrival process. From left to right, top to bottom: (a) Exponential Decay, (b) Hard sliding window, (c) Lagged sliding window, (d) Linear decay, (e) Tiered tracking, and (f) Unbounded infinite horizon. In all cases, the ground-truth exact aggregate cardinality (solid black line) is aligned with the median sketch estimate across $1,000$ Monte Carlo realizations. The shaded colored regions illustrate empirical 95\% credible intervals for a low-capacity sketch ($k=64$). The vertical dashed red line represents the end of the stream.}
  \label{fig:teaser}
\end{figure*}

In this paper, we introduce a continuous streaming priority sketch that natively tracks distinct cardinality over a broad class of temporal kernels. Close prior work trades one property for another: Forward-Decay priority samples~\cite{cormode2009forward} keep fixed state but cannot express backward kernels, while Inverse-Probability estimators~\cite{cohen2014all} admit arbitrary kernels by growing dense timestamped states, updated on every arrival. We achieve both properties without structural metadata or synchronized orchestration, using a continuous, memoryless state supporting a unified Horvitz-Thompson estimator via Importance Sampling. Figure~\ref{fig:teaser} illustrates its dynamics: a single sketch type tracking diverse temporal profiles, from sliding windows to exponential decays. Our contributions are:
\begin{itemize}[label={-}, leftmargin=*]
    \item \textbf{New Analytical Capabilities:} We show that a fixed-capacity, hash-coordinated decayed priority sample, coupled with an Importance Sampling estimator can evaluate distinct counts over a broad class of temporal kernels, using a single data structure.
    \item \textbf{Efficiency:} We compress temporal dynamics into low-bit representations, eliminating explicit timestamps, time-bucketing, and pointer-chasing, and delivering state-of-the-art throughput and memory footprint while preserving distributed mergeability.
    \item \textbf{Analysis:} We characterize admissible (tail-compatible) kernels, extend priority-sampling unbiasedness and variance bounds to this setting, and derive closed-form optimal decay rates.    
\end{itemize}
A benchmarking harness, binaries, data, and artifacts necessary to reproduce the results in this work are made available\footnote{\url{https://github.com/feedzai/time-aware-count-distinct-sketches}}.

\section{Background}
\label{sec:background}

Weighted distinct counting over data streams is rooted in probabilistic structures like the HyperLogLog (HLL)~\cite{flajolet2007hyperloglog}, $k$-Minimum Values (KMV)~\cite{10.1007/3-540-45726-7_1}, Compressed Probabilistic Counting~\cite{lang2017back}, or Priority Sampling~\cite{duffield2007priority}. In static settings, these algorithms achieve memory compression by tracking global extremes (e.g., maximum hash values). However, extending them to support temporal dynamics, such as sliding windows, breaks their core mechanism: global extremes eventually expire, but dropping an expired extreme discards the hidden history of duplicate items that arrived underneath. This conflict makes unbiased temporal cardinality estimation notoriously difficult~\cite{datar2002maintaining, gemulla2008sampling}.

To accommodate elapsed time, engineering efforts for temporal stream aggregates with sketches build over structural and discrete workarounds. These advances are not limited to distinct counting, and fall into four broad categories.

\begin{table*}[t]
\centering
\caption{Tail-compatible temporal kernels explored in this generalized cardinality estimation framework, parameterized by the elapsed time (age) of observed items.}
\label{tab:kernel_examples}
\renewcommand{\arraystretch}{1.25}
\begin{tabular}{ p{3.1cm} p{3.1cm} p{10.5cm} }
\toprule
\textbf{Kernel} & \textbf{Definition $K(\tau)$} & \textbf{Description} \\ 
\midrule
\textbf{Infinite Horizon} & $1$ & Standard unweighted distinct counting; without temporal decay. \\
\textbf{Sliding Window} & $\mathbb{I}(\tau < W)$ & Restricts the aggregation to active events within a trailing duration of length $W$. \\
\textbf{Lagged Window} & $\mathbb{I}(W_1 \le \tau < W_2)$ & Delayed inclusion; for events occurring within a specific historical time band. \\
\textbf{Linear Decay} & $\max\left(0, 1 - \tau / W\right)$ & Gradual phase-out; weights diminish linearly until a hard cut-off at age $W$. \\
\textbf{Exponential Decay} & $\exp(-\lambda \tau)$ & Memoryless continuous discounting with decay rate $\lambda$. \\
\textbf{Step-wise Decay} & $\sum_{i=1}^m \gamma_i \mathbb{I}(\tau < W_i)$ & Tiered tracking; weights drop discretely across multiple time-buckets. \\
\bottomrule
\end{tabular}
\end{table*}

\paragraph{Value-Retaining Structures} 
Methods that attach temporal metadata, such as timestamps or expiry thresholds, to retained items~\cite{cormode2007time, dasgupta2016framework}, track lists of \textit{future possible maxima}~\cite{chabchoub2010sliding}, or keep candidate sets for bounded priority sampling~\cite{gemulla2008sampling}. It includes inverse-probability estimators~\cite{cohen2014all} that evaluate arbitrary decayed statistics from a data structure, but retain dense timestamped entries, inserting and cleaning up on every arrival. Such designs support exact expiry at the cost of memory-intensive cleanup and heavier data structures.

\paragraph{Architectural Orchestration \& Bucketing} 
Systems that split data streams into discrete blocks of time or parallel sketches, using shifting and merging operations to approximate moving windows. Foundational approaches utilize Exponential Histograms~\cite{datar2002maintaining} or cascaded variants~\cite{cohen2003maintaining} to bound relative error, while later iterations evaluate functions over overlapping blocks~\cite{braverman2007smooth}. Though standard practice in commercial stream engines, the approaches prevent smooth, continuous decay, and incur merging overhead. They further introduce discrete ``stair-step'' approximation errors rather than offering true temporal fluidity.

\paragraph{Sweepers, Timers \& Probabilistic Decrements}
Methods that deploy asynchronous mechanisms to age or zero-out sketch buckets over time. Examples include attaching clocks to buckets decremented by sweeping threads~\cite{chen2021out}, deploying staggered register resets~\cite{cornacchia2022staggered}, or using discrete time differences to trigger probabilistic binomial decrements~\cite{huang2025sp}. These strategies successfully compress operational state, but introduce discrete error boundaries. Because decay is tied to physical sweeps of a pointer or timer, inactive items can be incorrectly retained until the clock physically reaches them.

\paragraph{Statistical Recalibration \& Quantization} 
Attempts to absorb stream dynamics through statistical frameworks, adaptive thresholds, or state quantization. Examples include two-stage conditional recalibrations~\cite{ting2022adaptive}, mapping exponential variables into discrete registers via \textit{Maximum Likelihood} estimators~\cite{qi2024qsketch}, mitigating sliding-window \textit{cardinality barrel-down} through bidirectional pointers~\cite{jing2025tardysketch}, and multi-phase online facility location algorithms~\cite{braverman2019improved}. While matching the space profile of static sketches, these methods lack unified operational elegance, and rely on multi-phase algorithms, expensive Newton-Raphson iterations, or complex structural coordination, falling short of a memoryless, in-place continuous decay.

Recent surveys confirm an industry-wide reliance on structural orchestration for temporal windowing~\cite{harmouch2017cardinality, verwiebe2023survey}, with the exception of exponential forward decay~\cite{cormode2009forward}, which ranks observations per arrival rather than distinct keys and cannot express broad backward kernels. Broadly, standard algorithms cannot natively ``forget'' old data, forcing a compromise between parallel time-bucketed sketches and dense metadata arrays, and a gap remains for a streaming, continuous decay model requiring no explicit metadata and answering broad temporal queries from a single shared state.

\section{A Kernel Weighted Definition of Cardinality}
\label{sec:problem_formulation}

Let $\mathcal{V}$ denote a countably infinite set of unique identifiers. We define a data stream $S$ as a time-ordered sequence of events,
\[
S = \{(c_1,t_1), (c_2,t_2), \dots \},
\]
where each item $c_i \in \mathcal{V}$ arrives at timestamp $t_i \ge 0$. To track the recency of any item $c$ at a query time $t$, we record its most recent observation:
\[
T_c(t) = \max \big\{ t_i \mid (c_i, t_i) \in S, \, c_i = c, \text{ and } t_i \le t \big\}.
\]
This defines the elapsed time, or \textit{age}, of an observed item at time $t$ as $\tau_c(t) = t - T_c(t)$.

To model the temporal relevance of historical data, we define a \textit{kernel} $K: \mathbb{R}_{\geq 0} \to [0, 1]$, a measurable function mapping item age to an importance weight. Then, the exact kernel-weighted cardinality at time $t$ is defined as a sum of dynamic weights, i.e.
\begin{equation}
D_K(t) = \sum_{c \in \mathcal{V}(t)} K\big(\tau_c(t)\big),
\label{eq:aggregation}
\end{equation}
evaluated over the set of unique identifiers $\mathcal{V}(t)$ observed up to time $t$.

This formulation unifies static counting \cite{flajolet1985probabilistic, durand2003loglog, flajolet2007hyperloglog}, hard sliding windows \cite{chabchoub2010sliding, assaf2018pay, cornacchia2022designing}, and continuously decayed formulations \cite{cohen2003maintaining, cormode2007time, cormode2009forward}. Table~\ref{tab:kernel_examples} details target kernels explored in this work, which represent aggregation patterns required in modern stream processing.

\subsection{A Top-$k$ Priority Space Sketch}

To decouple sketch orchestration from the target aggregations, we project items into a dynamic priority space with a memoryless base weight. Following foundational mechanics on Priority Sampling~\cite{duffield2007priority} and inverse-probability sketches~\cite{cohen2014all}, we assume a continuous hash function $h : \mathcal{V} \to (0, 1)$ without structural collisions, assigning independent uniform random variables:
\[
h(c) \sim \text{Uniform}(0, 1).
\]
In line with forward-decay priority sampling~\cite{cormode2009forward}, we couple hash assignments with a base exponential decay; however, we enforce shared state across key duplicates.

\paragraph{State Space Definition}
For each distinct identifier $c \in \mathcal{V}(t)$, we define a time-dependent priority state $q_c(t) \in (0, \infty)$, s.t.
\[
q_c(t) = \frac{w_c(t)}{h(c)} \quad \text{with} \quad w_c(t) = \exp\big(-\lambda \cdot \tau_c(t)\big),
\]
where $\lambda > 0$ denotes a structural decay rate. Thus, items draw a Pareto-distributed priority continuously scaled down by an exponential weight. This decay presents the only memoryless choice: forward and backward decay coincide~\cite{cormode2009forward} and relative orderings are preserved over time, irrespective of arrival history. 

\begin{figure}[h!]
  \centering
  \includegraphics[width=\columnwidth]{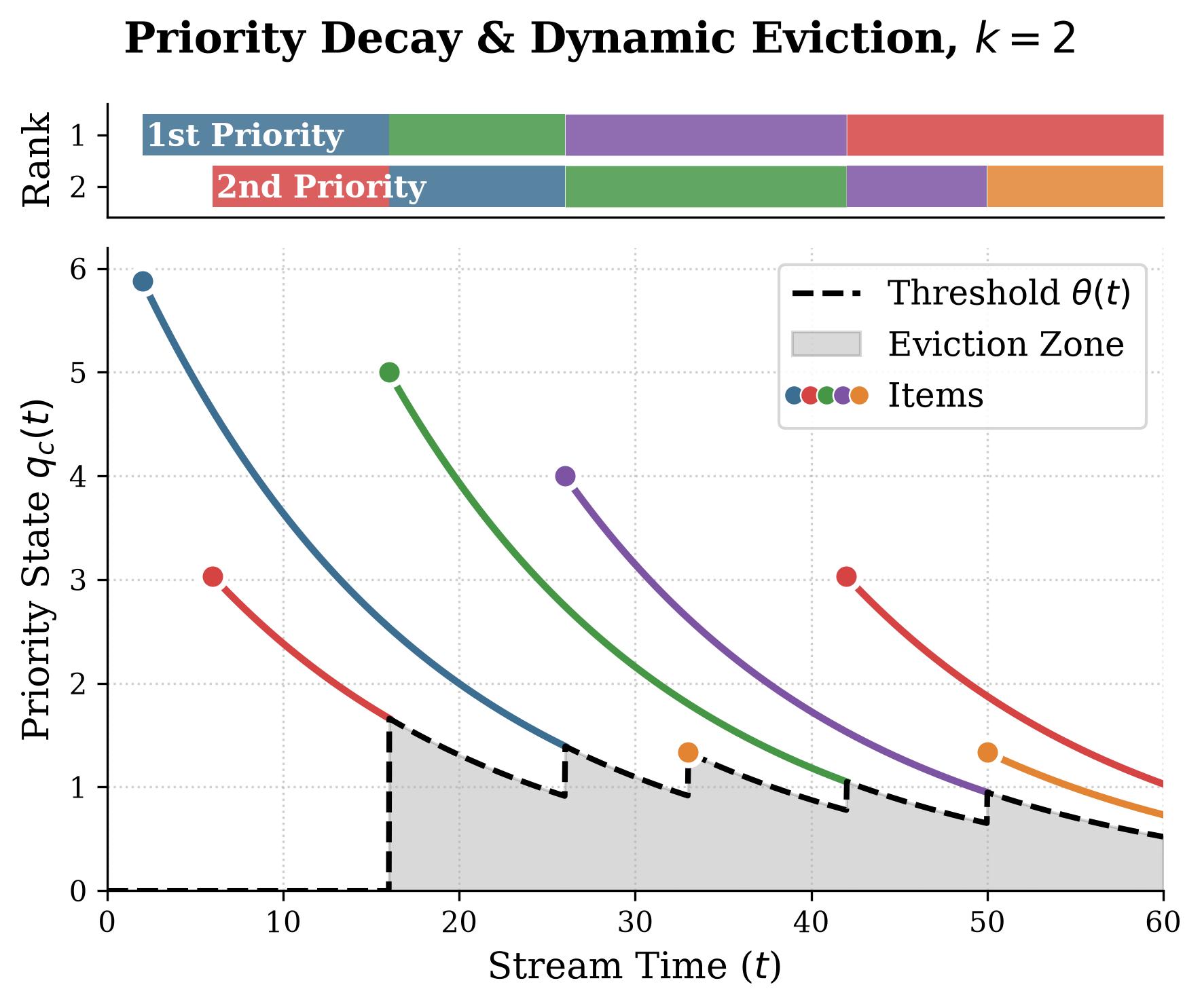}
  \caption{Mechanics for a sketch of $k=2$. Solid circles denote arrivals that reset priorities to $1/h(c)$. Subsequent exponential decay preserves relative orderings. A dynamic boundary $\theta(t)$ tracks the $(k+1)$-th state; new arrivals reset item age, elevate the boundary, and old items drop into eviction.}
  \label{fig:sketch_mechanics}
\end{figure}

\paragraph{Sketch}
We maintain a sketch $\mathcal{A}(t)$ of $k+1$ items with the \textit{largest} priorities, sorted in descending order:
\[
q_{(1)}(t) \ge q_{(2)}(t) \ge \dots
\]
The sketch's dynamic boundary $\theta(t)$ is defined by the $(k+1)$-th largest state:
\[
\theta(t) = q_{(k+1)}(t).
\]
An item $c$ is retained in the sketch iff $q_c(t) > \theta(t)$. This design enforces the continuous dynamic eviction pattern summarized in Figure~\ref{fig:sketch_mechanics}. As an older item's priority decays below $\theta(t)$, it is purged by recent arrivals, without requiring external sweepers or discrete time-buckets.

\subsection{A Unified Horvitz-Thompson Estimator}

We reconstruct the target cardinality $D_K(t)$ in Equation~\eqref{eq:aggregation} via \textit{Importance Sampling}~\cite{robert1999monte, tokdar2010importance}, weighting the target kernel value of each retained item by the reciprocal of its structural inclusion probability. Technical derivations supporting these results build upon the threshold mechanics of Priority Sampling~\cite{duffield2007priority, daliri2024simple}, and are detailed in Appendix~\ref{app:priority_sampling}.

The \textit{leave-one-out} inclusion probability for an item $c\in\mathcal{V}$ denotes the probability that the item is retained in the sketch, conditioned on the priorities of all other items. It is governed by its exponential sampling weight:
\[
q_c(t) > \theta_{\tinysetminus c}(t) \iff h(c) < \frac{w_c(t)}{\theta_{\tinysetminus c}(t)},
\]
where $\theta_{\tinysetminus c}(t)$ denotes the leave-one-out threshold, the $k$-th largest priority among all stream items excluding $c$, at query time $t\geq 0$. We note that $c$ is included in $\mathcal{A}(t)$ iff its priority exceeds $\theta_{\tinysetminus c}(t)$, and this coincides with the global dynamic boundary $\theta(t)$.

Since the random hash $h(c)$ is independent of its leave-one-out threshold, the inclusion probability evaluates to a cumulative distribution function:
\[
p_c(\theta_{\tinysetminus c}(t)) = P\left(q_c(t) > \theta_{\tinysetminus c}(t)\right) = \min\left(1, \frac{w_c(t)}{\theta_{\tinysetminus c}(t)}\right).
\]
Crucially, the base exponential weight $w_c(t)$ provides a strictly positive bijective mapping ensuring two properties:
\begin{itemize}[label={-}, leftmargin=*]
    \item \textbf{Proposal Distribution}: Because $p_c(\theta)>0$ for all $\theta\in\mathbb{R}_+$, it is a valid \textit{sampling distribution} in the \textit{domain} of kernels $K(\cdot)$.
    \item \textbf{Recoverable Age}: The \textit{age} of any retained item is algebraically recoverable via $\tau_c(t) = -\ln(w_c(t)) / \lambda$.
\end{itemize}
Thus, the sketch avoids blind spots for historical items and eliminates the memory overhead of storing timestamps.

\paragraph{Estimator}
By summing importance weights over the $k$ retained items in $\mathcal{A}(t)$ we define an inverse probability estimator~\cite{cohen2014all}, which retrospectively evaluates a query kernel $K$:
\[
\hat{D}_K(t) = \sum_{c \in \mathcal{A}(t)} \frac{K\big(\tau_c(t)\big)}{p_c(\theta)} = \sum_{c \in \mathcal{A}(t)} K\left(\frac{-\ln w_c(t)}{\lambda}\right) \frac{w_c(t) \vee \theta(t)}{w_c(t)}.
\]
The estimator is well-defined by the equivalence of the leave-one-out thresholds $\theta_{\tinysetminus c}(t)$ and dynamic boundary $\theta(t)$.

\paragraph{Bias and Variance}
By the Law of Iterated Expectations, conditioning on the independent leave-one-out thresholds $\theta_{\setminus c}(t)$ shows that the estimator is unconditionally unbiased across historical events, s.t. $\mathbb{E}\big[\hat{D}_K(t)\big] = D_K(t)$. Furthermore, we establish a \textit{finite-sample} variance upper bound:
\[
\text{Var}\big(\hat{D}_K(t)\big) \le \frac{D_w(t)}{k-1} \sum_{c \in \mathcal{V}(t)} \frac{K\big(\tau_c(t)\big)^2}{w_c(t)},
\]
for $k\geq 2$. This bound guarantees structural stability across kernels, where $D_w(t) = \sum_{c \in \mathcal{V}(t)} w_c(t)$ represents the true, exact cardinality of the base structural decay.

Asymptotically, as active stream weight exceeds sketch capacity ($D_w(t) \gg k$), individual leave-one-out thresholds concentrate around a deterministic boundary $\theta(t)$. Here, the conditional variance can be approximated by:
\begin{equation}
\text{Var}\big(\hat{D}_K(t) \mid \theta\big) \approx \sum_{\substack{c \in \mathcal{V}(t) \\ w_c(t) < \theta(t)}} \left( \frac{\theta(t)}{w_c(t)} - 1 \right) K\big(\tau_c(t)\big)^2.
\label{eq:variance}
\end{equation}

\begin{figure*}[h!]
  \centering
  \includegraphics[width=0.33\textwidth]{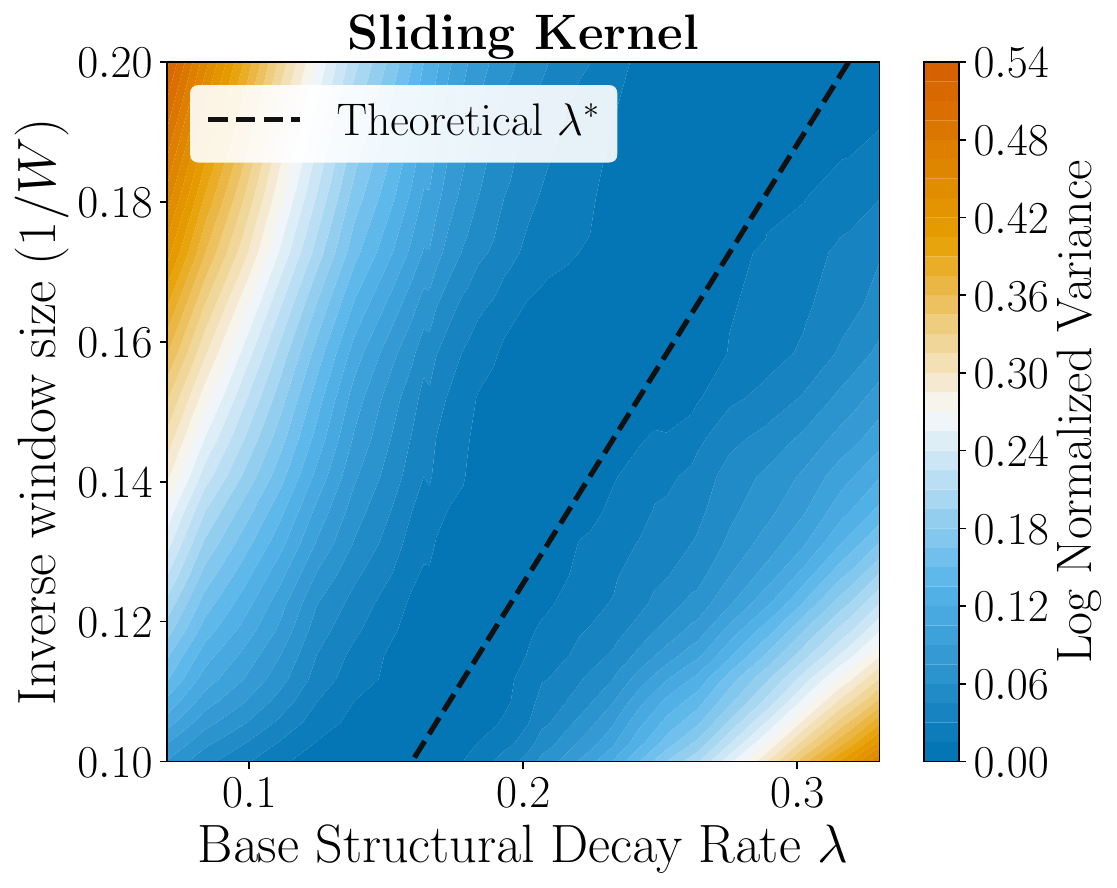}
  \includegraphics[width=0.33\textwidth]{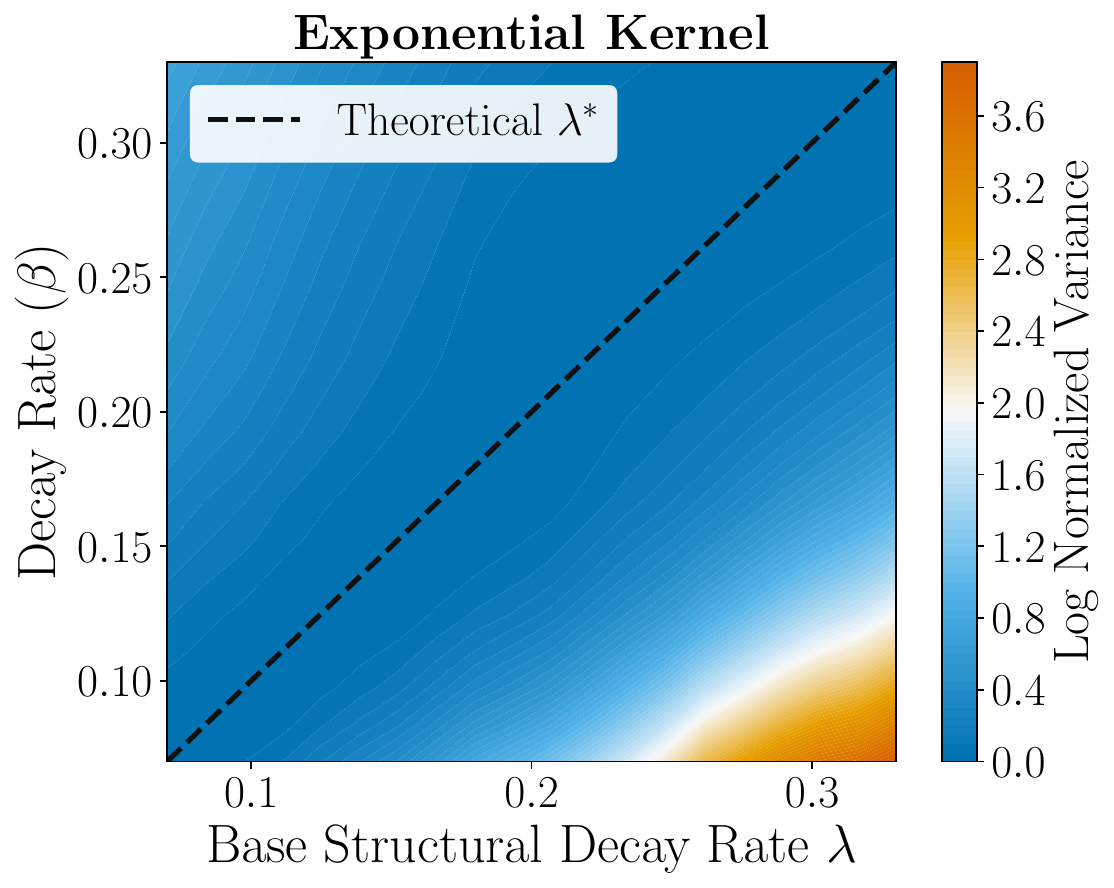}
  \includegraphics[width=0.33\textwidth]{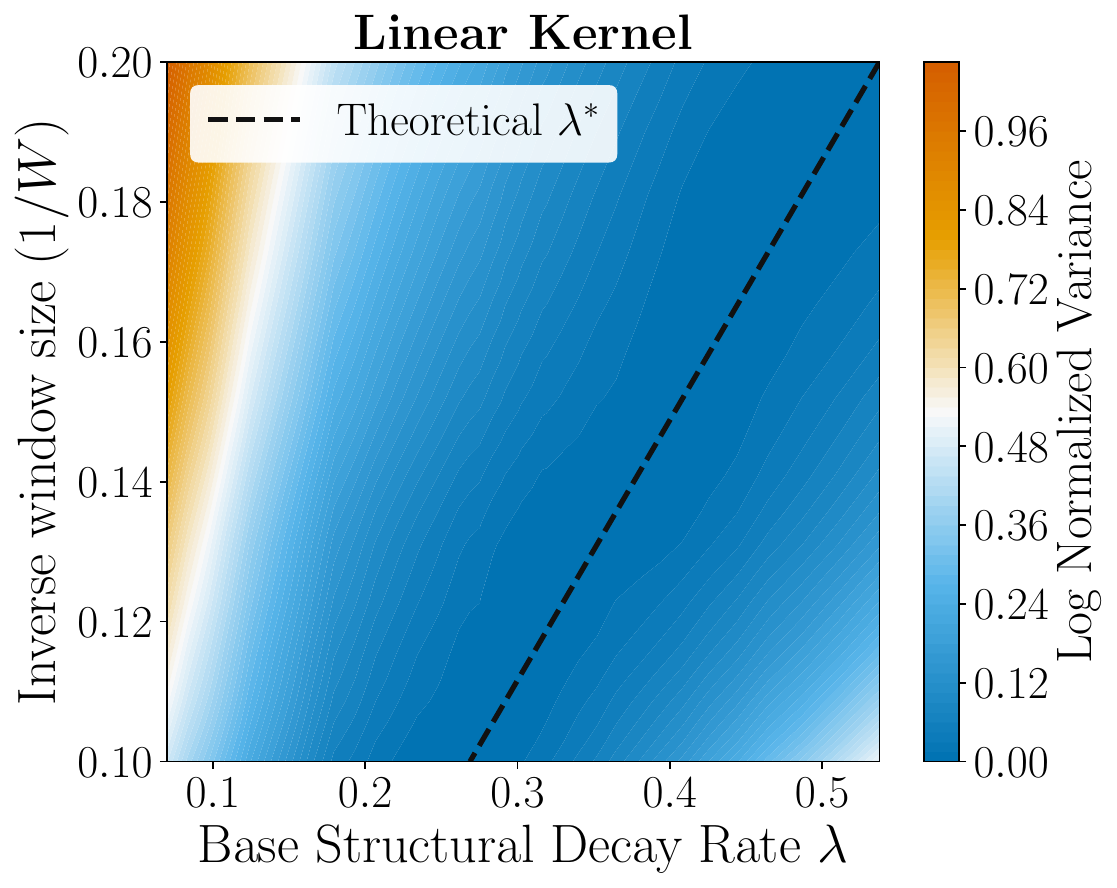}
  \caption{Empirical estimator variance across sliding window, linear, and exponential kernels, evaluated at equilibrium in a dense operational regime, for varying window sizes and decay rates. Variance is normalized by the theoretical minimum. Overlaid trajectories show the theoretically optimal closed-form decay rates $\lambda$, which align with numerical simulations.}
  \label{fig:optimal-lambda}
\end{figure*}

\subsection{Asymptotics \& Boundary Conditions}

Decoupling the structural weight $w_c(t)$ from the target kernel introduces boundary conditions governing sketch stability.

\paragraph{Tail Compatibility} 
As elapsed time $\tau \to \infty$, the base weight $w_c(t)$ becomes infinitesimally small, and the variance term in Equation~\eqref{eq:variance} scales proportional to:
\[
\frac{K(\tau_c(t))^2}{w_c(t)} = K(\tau_c(t))^2 \cdot e^{\lambda \tau_c(t)}.
\]
To prevent variance explosions, in Appendix~\ref{app:derivations} we show that the kernel $K(\tau)$ must be tail-compatible wrt the inverse structural weight distribution, i.e. satisfy an asymptotic variance integrability requirement:
\begin{equation*}
\int_0^\infty K(\tau)^2 \cdot e^{\lambda \tau} \, d\tau < \infty.
\end{equation*}
Kernels satisfying this condition are named \textit{tail-compatible}. Finite-support kernels (sliding/lagged windows) naturally truncate to zero and satisfy this constraint. Also, continuous decays remain integrable under a properly calibrated structural decay $\lambda$. For unbounded \textit{Infinite Horizon} queries where $K(\tau)=1$, tail-compatibility requires $\lambda \to 0^+$, reverting to classic bottom-$k$ estimators~\cite{10.1007/3-540-45726-7_1, cohen2014all}.

\paragraph{Capacity Regimes}
As further derived in the Appendix, inclusion probabilities asymptotically sum to capacity $k$, and the expected boundary in dense regimes resolves is $$\mathbb{E}[\theta(t)] \approx \frac{1}{k} \sum_{c \in \mathcal{V}(t)} w_c(t).$$ This continuous threshold allows smooth transitions between exact tracking and probabilistic estimation:
\begin{itemize}[label={-}, leftmargin=*]
    \item \textbf{Sparse Regime, $\sum_{c\in V(t)} w_c(t) \leq k$:} During cold-starts or aggressive decay, active items cannot fill the sketch. The boundary $\theta(t)$ collapses to zero, inclusion probabilities peak at $p_c(\theta) = 1$, and the estimator reverts to exact, deterministic tracking:
    \[
    \lim_{\theta \to 0} \hat{D}_K(t) = \sum_{c \in \mathcal{A}(t)} K\big(\tau_c(t)\big).
    \]
    \item \textbf{Dense Regime, $\sum_{c\in V(t)} w_c(t) \gg k$:} As stream volume saturates capacity, $\theta(t)$ grows. The estimator scales active items by $\frac{\theta(t)}{w_c(t)}$, with total variance constrained by Equation~\eqref{eq:variance}.
\end{itemize}

\subsection{Tuning the Optimal Structural Decay}
\label{sec:optimal_tuning}

Because the sketch decouples orchestration from the target query, statistical efficiency relies on the decay rate $\lambda$, which balances two opposing penalties:
\begin{itemize}[label={-}, leftmargin=*]
    \item \textbf{Tail Variance Inflation:} If $\lambda$ is large, $w_c(t)$ decays rapidly and estimator variance in Equation~\eqref{eq:variance} inflates exponentially.
    \item \textbf{Capacity Starvation:} If $\lambda$ is small, expired items retain structural weight. The boundary $\theta(t)$ rises and lowers inclusion probabilities, increasing variance.
\end{itemize}
Table~\ref{tab:optimal_lambda} presents optimal decay calibrations under an open population model with stable arrivals. Variance-minimizing derivations are shown in Appendix~\ref{app:derivations}, based on a continuous integral approximation to the discrete sum in Equation~\eqref{eq:variance}. We report Relative Standard Errors (RSE), which standardize error as a function of capacity $k$.

\begin{table}[h!]
\centering
\caption{Asymptotically variance-minimizing rates $\lambda$ and approximate Relative Standard Errors, for specific kernels.}
\label{tab:optimal_lambda}
\renewcommand{\arraystretch}{1.35}
\begin{tabular}{@{} p{2.7cm} p{2.6cm} p{2.4cm} @{}}
\toprule
\textbf{Kernel $K(\tau)$} & \textbf{Optimal Rate ($\lambda$)} & \textbf{Approx. RSE} \\ 
\midrule
Static (Infinite) & $\lambda \to 0^+$ & $1.000 / \sqrt{k}$ \\
Exponential ($\beta$) & $\lambda = \beta$ & $1.000 / \sqrt{k}$ \\
Linear Decay ($W$) & $\lambda \approx 2.6884 / W$ & $1.065 / \sqrt{k}$ \\
Sliding Window ($W$) & $\lambda \approx 1.5936 / W$ & $1.242 / \sqrt{k}$ \\
Lagged ($W_1, W_2$) & Numerical Root & $\sqrt{f(W_1, W_2)} / \sqrt{k}$ \\
\bottomrule
\end{tabular}
\end{table}

Figure~\ref{fig:optimal-lambda} contrasts theoretical derivations with empirical simulations, showing alignment across sliding window, linear, and exponential kernels, which admit closed-form solutions. Crucially, error profiles around optimal rates are forgiving, so one sketch can serve multiple queries (e.g., linear decay and sliding window) when their optimal rates align closely.

\paragraph{Step-Wise Kernels}
These are linear combinations of nested intervals. Their optimal decay rates lack constant bounds and rely on user-defined parameters, such as interval weights $\gamma_i$ and boundaries $W_i$. Thus, they require non-negativity and normalization constraints to ensure $K(\tau) \in [0, 1]$.

\subsection{Distributed Mergeability}
Our sketch relies on a consistent global hash function $h(c)$ and tracks maximum priorities. Thus, it remains trivially mergeable across distributed stream partitions.

Consider two sketches $\mathcal{K}_A(t)$ and $\mathcal{K}_B(t)$ built over independent streams, configured with a shared decay rate $\lambda$. For an item $c$ present in both streams, its global priority is the maximum of its base decayed weights:
$$q_c(t) = \frac{w_{c,A}(t) \vee w_{c,B}(t)}{h(c)} = q_{c,A}(t) \vee q_{c,B}(t).$$
Thus, a global merged state is obtained by taking the sketch union $\mathcal{K}_A(t) \cup \mathcal{K}_B(t)$, and:
\begin{itemize}[label={-}, leftmargin=*]
    \item Resolving \textbf{duplicate} keys, preserving their maximum weight,
    \item \textbf{Truncating} the data structure to the top $k+1$ states, to establish a new global threshold $\theta_{A\cup B}(t)$.
\end{itemize}
The merged state is equivalent to processing a unified stream, and the global threshold is lower bounded by $$\theta_{A \cup B}(t) \ge \theta_A(t) \vee \theta_B(t).$$
Since the operation relies on the maximum of independent hashes, distributed mergeability is an exact, lossless property. It preserves perfect idempotence and unbiasedness, bypassing the need for synchronization locks or empirical concurrency validations.

\section{Implementation}
\label{sec:implementation}

The continuous priority space from Section~\ref{sec:problem_formulation} supports a \textit{naive}, Min-Heap sketch akin to value-retaining heavy-hitter structures~\cite{ilyas2008survey, liu2011methods}. However, storing 8-byte floating-point weights $w_c$ and executing $O(\log k)$ tree rotations per update can bottleneck high-throughput streaming applications.

\subsection{Stochastic State Quantization}

We compress temporal decay into low-bit fractional states with $M \geq 256$ discrete levels~\cite{croci2022stochastic, qi2024qsketch}. Let $l_0 < l_1 < \dots < l_{M-1}$ define levels in $[0, 1]$, with $l_0 = 0$ and $l_{M-1} = 1$. A continuous weight $w_c \in [l_i, l_{i+1})$ is projected into a discrete state $\tilde{w}_c$ via stochastic rounding:
\[
\tilde{w}_c = 
\begin{cases} 
l_{i+1} & \text{with prob. } p = \frac{w_c - l_i}{l_{i+1} - l_i}, \\
l_i & \text{with prob. } 1 - p = \frac{l_{i+1} - w_c}{l_{i+1} - l_i}.
\end{cases}
\]
In a streaming context, weights undergo repeated in-place decay and recursive rounding:
\[
\tilde{w}_c(t_n) = \text{Quantize}\Big(\tilde{w}_c(t_{n-1}) \cdot \exp(-\lambda(t_n - t_{n-1}))\Big).
\]
This defines a decaying martingale, i.e. $\mathbb{E}[\tilde{w}_c(t_n)] = w_c(t_n)$. Since uniform hash draws $h(c)$ are independent of weights, a quantized priority $\tilde{q}_c = \tilde{w}_c / h(c)$ remains unbiased. The sketch simply shifts to tracking a quantized boundary $\tilde{\theta} = \tilde{q}_{k+1}$, retaining items iff $\tilde{q}_c > \tilde{\theta}$.

\paragraph{Quantization Level Spacing}
Elapsed time in the sketch is recovered logarithmically, i.e. $\tilde{\tau}_c = -\ln(\tilde{w}_c)/\lambda$. If quantization levels in $[0, 1]$ are uniformly spaced, uncertainty in the infinite tail of decayed items explodes, and we demonstrate this effect empirically in Subsection~\ref{sec:stats-eval}.

To bound relative quantization noise across all scales (see Appendix~\ref{app:quantization}), we enforce logarithmic spacing of levels via a \textbf{geometric progression}: \(l_{i+1}/l_i \approx 1 + 2\epsilon = \gamma\).
We anchor a minimum active weight $l_1 = 10^{-8}$ and expand geometrically to $l_{M-1} = 1.0$. At runtime, we cache boundaries in a \textbf{Look-Up Table} to project continuous weights to discrete indices in \(O(1)\). The multiplier $\gamma$ resolves via:
$$1.0 = l_1 \cdot \gamma^{M-2} \implies \gamma = \exp\left( \frac{-\ln(l_1)}{M - 2} \right).$$
Algebraically, a weight $w_c$ maps to its cache index $i$ s.t.
$$i = \left\lfloor \frac{\ln(w_c)}{\ln(\gamma)} \right\rfloor + M - 1.$$
Weights decaying below $l_1$ round to $l_0=0$, acting as a garbage collector for expired history.

\subsection{A Cache-Local Array Architecture}

Quantization alters weight orderings, rendering priority-order structures inefficient due to $O(k)$ lookups required for deduplication. To eliminate pointer-chasing and object-allocation overheads, we implement a hardware-accelerated, cache-local data structure using hash-ordering, and two parallel primitive arrays~\cite{pub:16497}. This includes a (i) \texttt{long} array for item hashes and (ii) a low-bit primitive (e.g., packed \texttt{10-bit} or \texttt{byte} type) for quantized weights. This guarantees data locality and leverages SIMD vectorization optimizations~\cite{polychroniou2015rethinking}, fitting within L1/L2 CPU caches in common high-throughput, low-latency streaming applications. Our reference implementation is provided as a pre-compiled binary.

Algorithm~\ref{alg:update} outlines insertion and eviction mechanics for ordered arrivals, optimized via three core techniques:
\begin{itemize}[label={-}, leftmargin=*]
    \item \textbf{Fast-Path Boundary Rejection:} Most events are discarded in \(O(1)\) by decaying the cached boundary \(\theta\) to the present. Because an item's priority is bounded by \(1/u \ge q_c(t)\), evaluating \(1/u \le \theta(t)\) ensures the fast-path never wrongly rejects an item. 
    \item \textbf{Vectorized Shifts:} Deletions and insertions are merged into a contiguous \textit{memmove} shift, leaning on parallelized SIMD/AVX vector instructions and outperforming \(O(\log k)\) pointer-chasing.
    \item \textbf{Lazy Decay \& Duplicates:} Stochastic decay is deferred until structural eviction. On slow-paths, we vectorize decay, sync \(t_{\text{lag}}=t\), and cache the new minimum priority index. This resolves duplicates: re-observed items refresh their weight to $1.0$ at the new reference time.
\end{itemize}
We refer the reader to our documentation for generalizations to out-of-order streams, as well as inverse hash optimizations and deterministic tie-breaking guarantees.

\begin{algorithm}[t!]
\caption{Sketch update for arrival \((c, t)\)}
\label{alg:update}
\begin{algorithmic}[1]
\Require Hash array \(h[0..k]\) (sorted), weights \(w[0..k]\), size \(n\), ref. time \(t_{\text{lag}}\), min index \(m\)
\State Hash item: \(u \gets \textsc{Hash}(c)\)
\If{\(n = k+1\) \textbf{and} \(u \cdot w[m] \cdot e^{-\lambda (t - t_{\text{lag}})} \ge 1\)}
    \State \Return \Comment{Fast path: Safely reject}
\EndIf
\State \(w \gets \textsc{Quantize}\left(w \cdot e^{-\lambda (t - t_{\text{lag}})}\right)\);\ \(t_{\text{lag}} \gets t\) \Comment{Lazy decay}
\State \(i \gets \textsc{BinarySearch}(h[0..n-1], u)\)
\If{$i$ exists}
    \State \(w[i] \gets 1.0\) \Comment{Duplicate: Refresh age at \(t_{\text{lag}}\)}
\ElsIf{\(n < k+1\)}
    \State \textsc{ShiftInsert}\((h, w, i, u, 1.0)\);\ \(n \gets n + 1\)
\Else
    \State \textsc{ShiftReplace}\((h, w, \text{del}{=}m, \text{add}{=}i, u, 1.0)\) \Comment{Memmove}
\EndIf
\State \(m \gets \textsc{ArgMin}_j\, w[j]/h[j]\) \Comment{Minimum search}
\end{algorithmic}
\end{algorithm}

\subsection{Quantization Estimator Uncertainty}
Replacing exact weights with quantized states \(\tilde{w}_c\) alters the modified inclusion probability
$$\tilde{p}_c(\tilde{\theta}) = \min(1, \tilde{w}_c / \tilde{\theta}).$$
Hence, the unified Horvitz-Thompson estimator dynamically evaluates to:
\[
\hat{D}_K(t) = \sum_{c \in \mathcal{K}} K\left( \frac{-\ln \tilde{w}_c(t)}{\lambda} \right) \frac{\tilde{w}_c(t) \vee \tilde{\theta}(t)}{\tilde{w}_c(t)}.
\]
As detailed in Appendix~\ref{app:quantization}, because stochastic rounding is a martingale without drift, \textbf{total variance for an item} recursively updated $N_c$ times since last arrival, irrespective of timestamps, accumulates to $$\text{Var}(\tilde{w}_c) \lesssim N_c \epsilon^2 w_c^2.$$
Under global lazy decay, \(N_c\) represents the number of \textit{global evictions} since the item arrived, and fresh arrivals reset \(N_c = 0\).

\paragraph{Bias}
Excluding exponential decay, kernels introduce non-linear transformations, and evaluation over stochastically rounded variables introduces cumulative bias. In Appendix~\ref{app:quantization}, we show that for continuously differentiable kernels under geometric spacing constraints, bias is bounded by:
\[
\left\vert \mathbb{E}[\hat{D}_K(t)] - D_K(t) \right\vert \lessapprox \frac{\epsilon^2}{2 \lambda^2} \sum_{c \in \mathcal{V}(t)} N_c \Psi_c,
\]
where $\Psi_c = \big\vert K''(\tau_c) + \lambda K'(\tau_c) \big\vert$. For instance, with an $8$-bit allocation and $M=256$ levels, it holds $\epsilon^2 \approx 0.0014$.

\noindent\textbf{Note:} While lazy decay allows $N_c$ to accumulate over time, the martingale property ensures bias remains negligible relative to base sketch errors ($1/\sqrt{k}$), which we validate empirically. Also:
\begin{itemize}[label={-}, leftmargin=*]
    \item Truncating expired weights below the minimum boundary $l_1$ introduces a negligible structural bias, and
    \item In discontinuous kernels (e.g. sliding windows) quantization introduces a minor jitter to age $\tilde{\tau}_c$, proportional to $\epsilon$, during jumps.
\end{itemize}

\paragraph{Variance}
Total sketch variance splits additively into Priority Variance and Quantization Noise:
\[
\text{Var}(\hat{D}_K) = \underbrace{\mathbb{E}_{\tilde{w}}\left[\text{Var}_U(\hat{D}_K \mid \{\tilde{w}_c\})\right]}_{\text{Priority Variance}} + \underbrace{\sum_{c \in \mathcal{V}(t)} \text{Var}_{\tilde{w}}\left( K(\tilde{\tau}_c) \right)}_{\text{Quantization Noise}}.
\]
The cumulative quantization noise for smooth kernels is furthermore bounded by:
\[
\text{Var}_{\tilde{w}}\left( K(\tilde{\tau}_c) \right) \lesssim \frac{N_c \epsilon^2}{\lambda^2} K'(\tau_c)^2.
\]
Since $K'(\tau_c)^2$ is either constant or shrinks to zero, this is dominated by $N_c$ and resets on subsequent observations.

\section{Systems Evaluation}
\label{sec:systems-eval}

We evaluate the \textit{computational efficiency} (memory footprint, throughput, latency), scalability, sensitivity to key skew and statistical correctness of our sketch against established baselines. We seek scalable architectures with available reference implementations, while also grounding our evaluation against classical paradigms. 

\paragraph{Baselines}
Standard repositories like \textit{Apache DataSketches}~\cite{apachedatasketches} lack native frameworks for continuous decay, while foundational models for exponential histograms, tuple sketches, or adaptive sampling \cite{datar2002maintaining, cohen2003maintaining, braverman2007smooth, cormode2007time, ting2022adaptive} describe generalized systems rather than structures optimized for cardinality estimation. Furthermore, modern theoretical proposals like TardySketch~\cite{jing2025tardysketch} have inaccessible repositories at the time of evaluation.

Thus, we ground our evaluation against three methods. First, a re-implementation of the classical \textit{value-retaining structure} \textbf{DGIM-PCSA}, an adaptation of Flajolet-Martin bitmaps~\cite{flajolet1985probabilistic} using $64$-bit timestamps to expire history~\cite{datar2002maintaining}. Second, two modern \textit{orchestration} algorithms with available reference implementations: \textbf{Sliding HyperLogLog} (SlidingHLL)~\cite{chabchoub2010sliding} and \textbf{Staggered HyperLogLog} (StaggeredHLL)~\cite{cornacchia2022staggered}. We optimize Java ports retaining faithfulness to original systems, and make benchmarking suites available. We note, unlike our architecture, these methods do not aggregate distinct counts over a broad class of temporal kernels.

Finally, we evaluate our sketch (\textit{ArraySketch} in tables) in two configurations: (i) a $10$-bit quantized state and (ii) an exact floating-point baseline. In some experiments, we also show a high-throughput native exponential decay that \textbf{bypasses Importance Sampling} overheads, to demonstrate the limits of our cache-local primitive.

\paragraph{Setup}
Benchmarks execute on a dedicated \textbf{AWS EC2} \texttt{m6a.large} instance (2 vCPUs, 8GB RAM, x86-64) running \textit{Amazon Linux} and Java (Amazon Corretto 25.0.4.8.1). Throughput and latency are captured via the \textit{Java Microbenchmark Harness} to minimize measurement noise~\cite{georges2007statistically, costa2019s}. To manage object-allocation overhead, we deploy the low-latency \textit{Z Garbage Collector} (ZGC), dedicating one core to GC work. This advantages opposing baselines by masking their cleanup costs, and will highlight the computational dominance of our zero-allocation primitive. Also, to eliminate thermal throttling confounders and ensure sketches reach steady-state equilibrium, all executions discard a 30-second warmup phase.

\begin{table*}[t]
    \centering
    \caption{Performance across synthetic regimes, measured at steady state under continuous ingestion. Sketch configurations are locked to approximately 2\% \textit{MRAE} in the Dense regime. Ground Truth Cardinality measures the average active number of distinct items in a window. Accuracy is omitted for native exponential decays, which track a different aggregate.}
    \label{tab:hero-systems}
    \renewcommand{\arraystretch}{1.14}
    \setlength{\tabcolsep}{2.3pt}
    \begin{tabular}{l c cc c cc ccc}
        \toprule
        \multirow{2}{*}{\textbf{Regime \& Algorithm}} & 
        \textbf{Cardinality} & 
        \multicolumn{2}{c}{\textbf{Storage} (KiB)} & 
        \textbf{Throughput} & 
        \multicolumn{2}{c}{\textbf{Latency} (\(\mu\)s)} & 
        \multicolumn{3}{c}{\textbf{Accuracy} (\%)} \\
        \cmidrule(lr){2-2} \cmidrule(lr){3-4} \cmidrule(lr){5-5} \cmidrule(lr){6-7} \cmidrule(lr){8-10}
        & Avg Ground Truth & \textbf{Max} & \textbf{Avg} & (ops/ms) & \textbf{Mean} & \textbf{p99} & \textbf{MRAE} & \textbf{Bias} & \textbf{p99} \\
        \midrule

        \textbf{Super-Dense} & 454.3k & & & & & & & & \\
        \hspace{2mm} DGIM-PCSA (\(\lg m=10\))              & & 440  & 440                                & 174.4 \(\pm\) 21.4 & 5.60 \(\pm\) 0.00   & 6.8 & \textbf{0.78 \(\pm\) 0.66} & 0.53 \(\pm\) 0.90 & 2.84 \\
        \hspace{2mm} SlidingHLL (\(\lg K=11\))             & & 84.5 & 82.3                                &   7.3 \(\pm\) 0.2 & 137.40 \(\pm\) 0.01 & 156.7 & 0.80 \(\pm\) 0.15 & \textcolor{softred}{\textbf{-0.79 \(\pm\) 0.16}} & \textbf{2.03} \\
        \hspace{2mm} StaggeredHLL (\(p=11\))               & & 48.0 & 48.0                                &  28.1 \(\pm\) 0.2 & 35.99 \(\pm\) 0.00  & 50.3 & 3.57 \(\pm\) 1.23 & -0.40 \(\pm\) 4.51 & 7.94 \\
        \hspace{2mm} \textbf{ArraySketch (\(k=2048\))}     & & & & & & & & & \\
        \hspace{4mm} \(\llcorner\) Sliding Window (10-bit) & & \textbf{18.5} & \textbf{18.5}              & 261.6 \(\pm\) 0.6 & 3.85 \(\pm\) 0.00 & 5.3 & 1.97 \(\pm\) 1.50 & 1.72 \(\pm\) 1.75 & 5.53 \\
        \hspace{4mm} \(\llcorner\) Sliding Window (FP32)   & & 24.0 & 24.0   & \textbf{292.0 \(\pm\) 2.0} & \textbf{3.46 \(\pm\) 0.00} & \textbf{4.3} & 2.31 \(\pm\) 1.68 & 2.15 \(\pm\) 1.85 & 5.82 \\
        \rowcolor{gray!12} \hspace{4mm} \(\llcorner\) Base Exp. (FP32)       & & 24.0 & 24.0 & 8909.1 \(\pm\) 178.8 & 0.15 \(\pm\) 0.00 & 0.4 & -- & -- & -- \\
        \midrule
 
        \textbf{Dense} & 26.3k & & & & & & & & \\
        \hspace{2mm} DGIM-PCSA (\(\lg m=10\))              & &  440 &  440 &  \textbf{285.7 \(\pm\) 24.7} & 3.57 \(\pm\) 0.00 & \textbf{4.03} & \textcolor{paleblue}{\textbf{1.87 \(\pm\) 0.52}} & -0.10 \(\pm\) 1.38 & \textbf{5.68} \\
        \hspace{2mm} SlidingHLL (\(\lg K=11\))             & & 47.2 & 45.7 & 13.8 \(\pm\) 0.6 & 72.01 \(\pm\) 0.00 & 85.4 & \textcolor{paleblue}{\textbf{1.76 \(\pm\) 0.48}} & -0.01 \(\pm\) 1.27 & 5.75 \\
        \hspace{2mm} StaggeredHLL (\(p=11\))               & & 48.0 & 48.0 & 26.4 \(\pm\) 0.1 & 36.86 \(\pm\) 0.00 & 51.7 & \textcolor{paleblue}{\textbf{2.08 \(\pm\) 0.60}} & \textcolor{softred}{\textbf{1.36 \(\pm\) 1.22}} & 6.61 \\
        \hspace{2mm} \textbf{ArraySketch (\(k=2048\))}     & & & & & & & & & \\
        \hspace{4mm} \(\llcorner\) Sliding Window (10-bit) & & \textbf{18.5} & \textbf{18.5} & 129.4 \(\pm\) 1.2 & 7.74 \(\pm\) 0.01 & 40.0 & \textcolor{paleblue}{\textbf{2.17 \(\pm\) 0.69}} & -0.90 \(\pm\) 1.50 & 7.15 \\
        \hspace{4mm} \(\llcorner\) Sliding Window (FP32)   & & 24.0 & 24.0 & 284.5 \(\pm\) 0.7 & \textbf{3.55 \(\pm\) 0.00} & 5.3 & \textcolor{paleblue}{\textbf{2.05 \(\pm\) 0.55}} & -0.13 \(\pm\) 1.53 & 6.87 \\
        \rowcolor{gray!12} \hspace{4mm} \(\llcorner\) Base Exp. (FP32)        & & 24.0 & 24.0 & 6760.9 \(\pm\) 116.4 & 0.18 \(\pm\) 0.00 & 1.8 & -- & -- & -- \\
        \midrule
        
        \textbf{Sparse} & 59 & & & & & & & & \\
        \hspace{2mm} DGIM-PCSA (\(\lg m=10\))              & & 440 & 440    & \textbf{949.0 \(\pm\) 370.4}                & \textbf{1.03 \(\pm\) 0.00} & \textbf{1.2} & \textcolor{softred}{\textbf{2218 \(\pm\) 1.70}} & \textcolor{softred}{\textbf{2218 \(\pm\) 1.70}} & \textcolor{softred}{\textbf{3101}} \\
        \hspace{2mm} SlidingHLL (\(\lg K=11\))             & & \textbf{8.7} & \textbf{8.4} & 32.1 \(\pm\) 2.8    & 30.92 \(\pm\) 0.00 & 41.2 & 7.69 \(\pm\) 0.14 & \textcolor{softred}{\textbf{-7.69 \(\pm\) 0.14}} & 11.96 \\
        \hspace{2mm} StaggeredHLL (\(p=11\))               & & 48.0 & 48.0 & 25.3 \(\pm\) 0.1 & 39.69 \(\pm\) 0.00 & 55.7 & 7.89 \(\pm\) 0.19 & \textcolor{softred}{\textbf{-3.72 \(\pm\) 0.33}} & 24.33 \\
        \hspace{2mm} \textbf{ArraySketch (\(k=2048\))}     & & & & & & & & & \\
        \hspace{4mm} \(\llcorner\) Sliding Window (10-bit) & & 11.6 & 11.5 & 101.7 \(\pm\) 1.4 & 9.92 \(\pm\) 0.01 & 16.0 & 0.93 \(\pm\) 0.01 & -0.70 \(\pm\) 0.01 & 4.84 \\
        \hspace{4mm} \(\llcorner\) Sliding Window (FP32)   & & 15.0 & 15.0 & 485.8 \(\pm\) 6.2 & 2.09 \(\pm\) 0.00 & 2.5 & \textbf{0.73 \(\pm\) 0.00} & -0.73 \(\pm\) 0.00 & \textbf{4.62} \\
        \rowcolor{gray!12} \hspace{4mm} \(\llcorner\) Base Exp. (FP32)        & & 15.0 & 15.0 & 829.6 \(\pm\) 1.3 & 1.24 \(\pm\) 0.00 & 1.3 & -- & -- & -- \\
        \midrule
        
        \textbf{Sparse-Exact} & 34 & & & & & & & & \\
        \hspace{2mm} DGIM-PCSA (\(\lg m=10\))              & & 440 & 440 & 1372.3 \(\pm\) 98.2 & 0.81 \(\pm\) 0.00 & 0.86 & \textcolor{softred}{\textbf{3909 \(\pm\) 6.14}} & \textcolor{softred}{\textbf{3909 \(\pm\) 6.14}} & \textcolor{softred}{\textbf{5256}} \\
        \hspace{2mm} SlidingHLL (\(\lg K=11\))             & & \textbf{0.9} & \textbf{0.9} & 35.6 \(\pm\) 0.1 & 28.04 \(\pm\) 0.01 & 45.3 & 7.69 \(\pm\) 0.69 & \textcolor{softred}{\textbf{-7.69 \(\pm\) 0.69}} & 12.62 \\
        \hspace{2mm} StaggeredHLL (\(p=11\))               & & 48.0 & 48.0 & 25.2 \(\pm\) 0.2 & 39.31 \(\pm\) 0.01 & 56.0 & 11.42 \(\pm\) 0.69 & \textcolor{softred}{\textbf{-9.36 \(\pm\) 0.84}} & 31.91 \\
        \hspace{2mm} \textbf{ArraySketch (\(k=2048\))}     & & & & & & & & & \\
        \hspace{4mm} \(\llcorner\) Sliding Window (10-bit) & & \textbf{0.9} & \textbf{0.9} & 655.5 \(\pm\) 3.5 & 1.56 \(\pm\) 0.00 & 2.5 & 0.70 \(\pm\) 0.01 & -0.49 \(\pm\) 0.01 & 5.71 \\
        \hspace{4mm} \(\llcorner\) Sliding Window (FP32)   & & 1.2 & 1.2 & \textbf{3341.5 \(\pm\) 34.1} & \textbf{0.33 \(\pm\) 0.01} & \textbf{0.5} & \textbf{0.48 \(\pm\) 0.00} & -0.48 \(\pm\) 0.00 & \textbf{5.26} \\
        \rowcolor{gray!12} \hspace{4mm} \(\llcorner\) Base Exp. (FP32)        & & 1.2 & 1.2 & 6455.5 \(\pm\) 80.5 & 0.19 \(\pm\) 0.00 & 0.2 & -- & -- & -- \\
        \midrule
        
        \textbf{Jittered} & 19.4k & & & & & & & & \\
        \hspace{2mm} DGIM-PCSA (\(\lg m=10\))              & & 440 & 440 & 258.1 \(\pm\) 16.3 & 3.99 \(\pm\) 0.01 & \textbf{5.6} & 11.97 \(\pm\) 0.46 & \textcolor{softred}{\textbf{10.40 \(\pm\) 1.16}} & \textcolor{softred}{\textbf{96.30}} \\
        \hspace{2mm} SlidingHLL (\(\lg K=11\))             & & 47.4 & 41.0 & 14.5 \(\pm\) 0.2 & 69.43 \(\pm\) 0.01 & 85.1 & 1.99 \(\pm\) 0.53 & -0.27 \(\pm\) 1.25 & 7.15 \\
        \hspace{2mm} StaggeredHLL (\(p=11\))               & & 48.0 & 48.0 & 26.8 \(\pm\) 2.2 & 38.13 \(\pm\) 0.00 & 52.9 & 13.91 \(\pm\) 0.55 & \textcolor{softred}{\textbf{4.01 \(\pm\) 1.11}} & \textcolor{softred}{\textbf{125.43}} \\
        \hspace{2mm} \textbf{ArraySketch (\(k=2048\))}     & & & & & & & & & \\
        \hspace{4mm} \(\llcorner\) Sliding Window (10-bit) & & \textbf{18.5} & \textbf{18.5} & 98.1 \(\pm\) 2.0 & 10.19 \(\pm\) 0.01 & 39.9 & 1.96 \(\pm\) 0.41 & -0.49 \(\pm\) 1.11 & 6.48 \\
        \hspace{4mm} \(\llcorner\) Sliding Window (FP32)   & & 24.0 & 24.0 & \textbf{274.5 \(\pm\) 0.5} & \textbf{3.67 \(\pm\) 0.00} & 5.7 & \textbf{1.83 \(\pm\) 0.45} & 0.00 \(\pm\) 1.13 & \textbf{6.16} \\
        \rowcolor{gray!12} \hspace{4mm} \(\llcorner\) Base Exp. (FP32)  & & 24.0 & 24.0 & 3166.0 \(\pm\) 130.6 & 0.35 \(\pm\) 0.00 & 3.4 & -- & -- & -- \\
        \bottomrule
    \end{tabular}
\end{table*}

\begin{table*}[t]
    \centering
    \caption{Performance on IBM Transactions and Github workloads with configurations equivalent to synthetic workflows.}
    \label{tab:real-world}
    \renewcommand{\arraystretch}{1.14}
    \setlength{\tabcolsep}{4.3pt}
    \begin{tabular}{l c cc c cc ccc}
        \toprule
        \multirow{2}{*}{\textbf{Dataset \& Algorithm}} & 
        \textbf{Cardinality} & 
        \multicolumn{2}{c}{\textbf{Storage} (KiB)} & 
        \textbf{Throughput} & 
        \multicolumn{2}{c}{\textbf{Latency} (\(\mu\)s)} & 
        \multicolumn{3}{c}{\textbf{Accuracy} (\%)} \\
        \cmidrule(lr){2-2} \cmidrule(lr){3-4} \cmidrule(lr){5-5} \cmidrule(lr){6-7} \cmidrule(lr){8-10}
        & Avg Ground Truth & \textbf{Max} & \textbf{Avg} & (ops/ms) & \textbf{Mean} & \textbf{p99} & \textbf{MRAE} & \textbf{Bias} & \textbf{p99} \\
        \midrule

        \textbf{IBM Transactions} & 10.7k & & & & & & & & \\
        \hspace{2mm} DGIM-PCSA (\(\lg m=10\))              & & 440.0 & 440.0 & 174 & 5.68 & 11.45 & 5.71 \(\pm\) 1.01 & \textcolor{softred}{\textbf{3.53 \(\pm\) 2.88}} & \textcolor{softred}{\textbf{54.91}}  \\
        \hspace{2mm} SlidingHLL (\(\lg K=11\))             & &  39.0 &  33.8 & 7.93 &   126 &  171 & 1.83 \(\pm\) 0.39 & -0.59 \(\pm\) 1.42 & 6.26 \\
        \hspace{2mm} StaggeredHLL (\(p=11\))               & &  48.0 &  48.0 & 25.2 &  39.6 & 60.0 & 5.61 \(\pm\) 1.19 &  \textcolor{softred}{\textbf{3.46 \(\pm\) 1.46}} & 21.48 \\
        \hspace{2mm} \textbf{ArraySketch (\(k=2048\))}     & & & & & & & & & \\
        \hspace{4mm} \(\llcorner\) Sliding Window (10-bit) & &  \textbf{18.5} &  \textbf{18.5} & 86.2 &  11.6 & 51.2 & 1.76 \(\pm\) 0.39 & -0.95 \(\pm\) 0.91 & 5.59 \\
        \hspace{4mm} \(\llcorner\) Sliding Window (FP32)   & &  24.0 &  24.0 &  \textbf{269} &  \textbf{3.68} & \textbf{6.28} & \textbf{1.57 \(\pm\) 0.18} & -0.29 \(\pm\) 0.93 & \textbf{5.02} \\
        \rowcolor{gray!12} \hspace{4mm} \(\llcorner\) Base Exp. (FP32)        & &  24.0 &  24.0 &  2906 & 0.286 & 2.84 &   --   &   --   &  --  \\
        \midrule
        
        \textbf{GHArchive Events} & 2.02M & & & & & & & & \\
        \hspace{2mm} DGIM-PCSA (\(\lg m=10\))              & & 440.0 & 440.0 & 45.4 & 22.0 & 34.2 & \textbf{1.51 \(\pm\) 0.62} & -0.61 \(\pm\) 0.81 & \textbf{5.48} \\
        \hspace{2mm} SlidingHLL (\(\lg K=11\))             & & 105.6 & 100.5 &          7.14 &   140 &  290 & 2.29 \(\pm\)  1.60 & 1.67 \(\pm\) 2.16 &  7.36 \\
        \hspace{2mm} StaggeredHLL (\(p=11\))               & &  48.0 &  48.0 &          24.3 &  41.1 &   68 & 5.04 \(\pm\)  0.96 & 2.04 \(\pm\) 2.42 & 15.03 \\
        \hspace{2mm} \textbf{ArraySketch (\(k=2048\))}     & & & & & & & & & \\
        \hspace{4mm} \(\llcorner\) Sliding Window (10-bit) & &  \textbf{18.5} &  \textbf{18.5} &           242 &  4.11 &  5.6 & 2.49 \(\pm\) 0.43 & -0.46 \(\pm\) 2.27 & 7.84 \\
        \hspace{4mm} \(\llcorner\) Sliding Window (FP32)   & &  24.0 &  24.0 &           \textbf{269} &  \textbf{3.68} &  \textbf{4.9} & 2.50 \(\pm\)  0.61 & 0.18 \(\pm\) 2.41 & 8.30 \\
        \rowcolor{gray!12} \hspace{4mm} \(\llcorner\) Base Exp. (FP32)        & &  24.0 &  24.0 & 4878 & 0.097 & 0.13 &   --   &   --   &   --   \\

        \bottomrule
    \end{tabular}
\end{table*}

\paragraph{Workloads}
Performance depends on arrival intensity relative to window size. Because public datasets are snapshots that \textbf{conflate skew, burstiness, and temporal locality}, we first employ configurable synthetic streams to isolate algorithmic bottlenecks, and stress-test structures.  We draw arrivals from a symmetric Dirichlet distribution (concentration \(\alpha = 0.9\)) inducing a heavy-tailed key skew, and stressing deduplication mechanics. We evaluate five steady-state regimes in three categories:
\begin{itemize}[label={-}, leftmargin=*]
    \item \textbf{Super-Dense \& Dense}, where active cardinality generously exceeds sketch capacity,
    \item \textbf{Sparse \& Sparse-Exact}, where active volume hovers near capacity, or leaves sketches under-utilized, and
    \item \textbf{Jittered}, where bursty arrivals induce oscillations between saturation and starvation.
\end{itemize}
For clarity, our results map capacity regimes to the \textbf{average ground-truth cardinality} observed in a window.

We then validate these findings against two \textbf{public datasets}: \textit{IBM Transaction Fraud}~\cite{altman2019synthesizingcreditcardtransactions}, tracking merchants under key skew and sparsity, and a \textit{GHArchive} stream~\cite{grigorik_gharchive}, tracking dense user activity across millions of GitHub events in January 2024. All metrics are reported with approximate \(95\%\) Monte Carlo confidence intervals, derived by randomizing internal sketch mechanics, e.g. hash salting.

\subsection{End-to-End Performance}

Tables~\ref{tab:hero-systems} and~\ref{tab:real-world} summarize system metrics. To ensure fair comparisons, we restrict evaluations to hard sliding windows; the only subset of temporal queries that baselines natively support. As derived in Section~\ref{sec:problem_formulation}, our sketch evaluates all tail-compatible kernels via the same unified Horvitz-Thompson estimator, with zero additional overhead. 

Sketches are calibrated to deliver \textit{equivalent statistical efficiency}, targeting a Mean Relative Absolute Error (MRAE) of \(2\%\) in a reference \textbf{Dense} regime. Thus, we lock configurations \(k=2048\) for our sketch; with \(\lg K=11\) and \(p=11\) for HLL variants. The foundational (biased and memory intensive) DGIM-PCSA algorithm is only used as a speed baseline, and can only surpass our method in a few synthetic scenarios with low cardinality.

Overall, results validate claims of low memory footprint and robust stability of our method. In the reference dense environment, our $10$-bit quantized variant matches baseline \textit{MRAE} accuracy while consuming less than half the memory ($18.5$~KB versus \(\sim 48\)~KB) and delivering $5\times$ higher throughput ($129.4$~ops/ms). Furthermore, bypassing Importance Sampling to evaluate native exponential decays yields a $24\times$ throughput increase, demonstrating the raw speed of our cache-local architecture.

Importantly, our method remains stable across heterogeneous streams. By contrast, baselines lose accuracy or exhibit strong bias under sparse arrivals. \textit{SlidingHLL} degrades due to variance spikes when transitioning between Linear Counting and HLL regimes, while \textit{StaggeredHLL} balloons to $13.9\%$ \textit{MRAE} under jittered bursts, proving that periodic array resets fail to capture high-frequency temporal volatility. Conversely, our sketch naturally shrinks active memory ($0.9$~KB) and converges to near-exact tracking. We note the persistent \(-0.48\%\) bias in Sparse-Exact is a discrete-time simulation artifact caused by items landing exactly on the discontinuous sliding window boundary, not a mathematical failure. Also, results confirm that stochastic quantization operates as derived: reducing the footprint from $24.0$~KB to $18.5$~KB while incurring a negligible \(\sim 0.12\%\) absolute error penalty. 

Real-world evaluations in Table~\ref{tab:real-world} amplify these findings at high cardinality regimes. As our algorithm exploits amortized $O(1)$ fast paths, alternatives deliver much lower throughput at considerably higher latencies. The difference is orders of magnitude: from $8-25~ops/ms$ to $86-242~ops/ms$ depending on workload, consistently hitting $269~ops/ms$ without quantization. In all cases, we deliver these improvements while using less storage, and suffering no bias. Furthermore, in combination with an exponential decay kernel (not requiring of importance sampling overheads) our method becomes more accurate and can deliver a \textbf{lower-bound} of $4.9k~ops/ms$ under the heavy-workload GitHub dataset use case. Under the exponential kernel, it took only $30s$ to process the $148M$ input events end-to-end, and our evaluation was bottlenecked by the injector process, unable to deliver input data at a sufficient throughput. Finally, we note that had we chosen to use more storage, the algorithm could deliver improved accuracy.

\begin{figure*}[t]
  \centering
  \includegraphics[width=\textwidth]{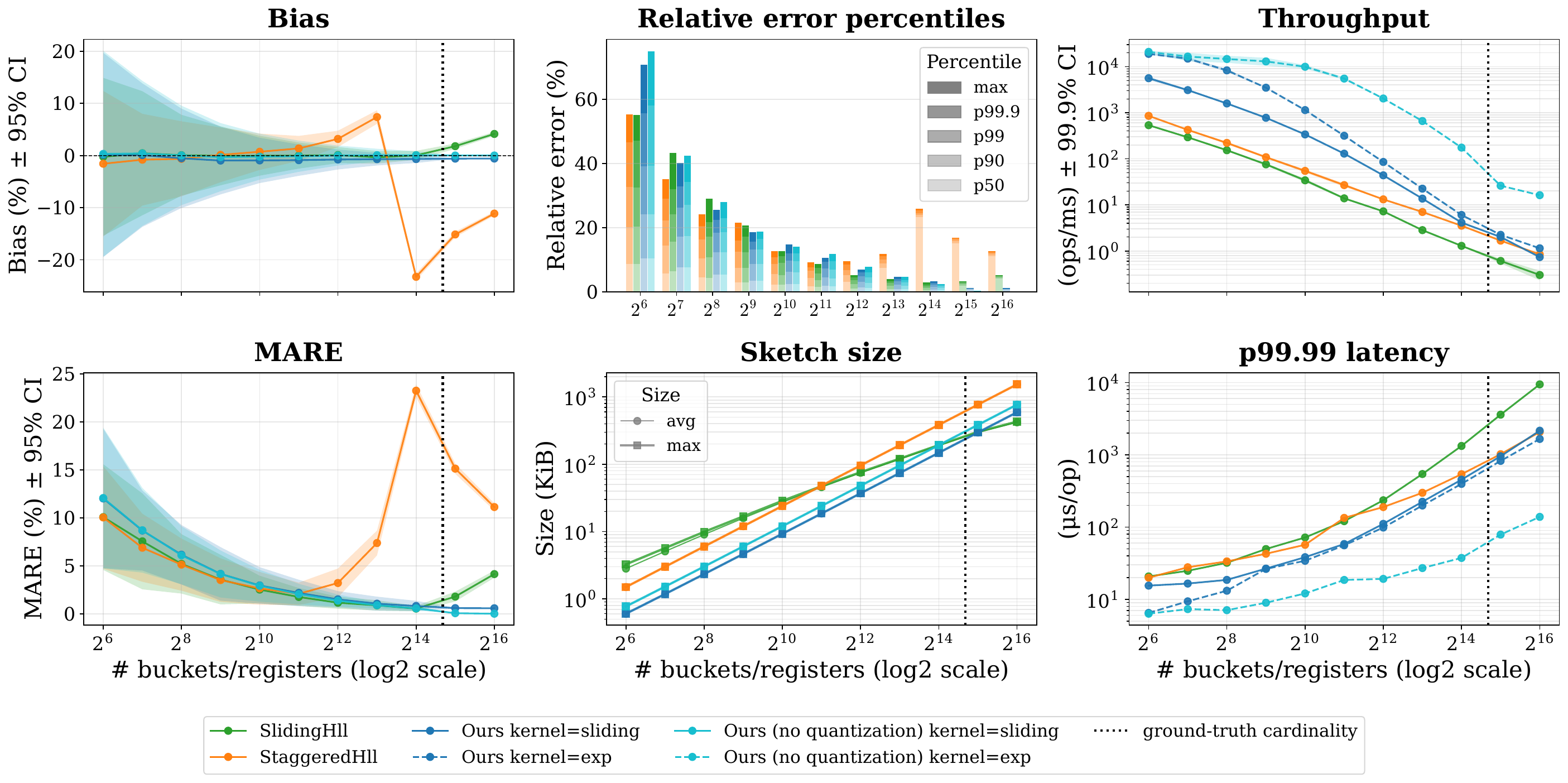}
  \caption{Continuous capacity sweep across sketches, demonstrating scalability and stability across the dense-to-sparse transition boundary. Our sketch maintains bounded error and superior tail (p99) latency across regimes.}
  \label{fig:scalability-sweep}
\end{figure*}

\paragraph{Scalability and Regime Transition}

We next sweep sketch capacity (from $64$ to $65$k registers/buckets) across a fixed stream, forcing the data structures across the \textit{dense-to-sparse} operational boundary, while measuring memory utilization, throughput, latency, and statistical efficiency. Figure~\ref{fig:scalability-sweep} details this evaluation, and confirms that as capacity grows and active streams cross the sparse transition boundary (vertical line), baselines destabilize, suffering bias and variance spikes. Conversely, our sketch maintains a tight, bounded error profile with hardware dominance. In dense saturation, the heavy object-allocation in baselines continuously triggers the ZGC, penalizing tail latency, while our zero-allocation structure remains superior across all regimes.

\paragraph{Sensitivity to key Skew}

Real streams exhibit heavy-tailed distributions where a small subset of ``hot'' keys accounts for vast volume. Thus, we simulate and transition a dense event stream from uniform to heavily skewed distributions, by parameterizing a symmetric Dirichlet distribution and shaping its concentration. Table~\ref{tab:skew-sensitivity} measures variations in tail latency and statistical bias.

\begin{table}[h!]
\centering
\caption{Sketch performance under varying degrees of entity imbalance in a dense regime.}
\label{tab:skew-sensitivity}
\renewcommand{\arraystretch}{1.14}
\setlength{\tabcolsep}{4.2pt}
\begin{tabular}{l c cc cc}
    \toprule
    \multirow{2}{*}{\textbf{Algorithm}} &
    \textbf{T-put} &
    \multicolumn{2}{c}{\textbf{Latency} (\(\mu\)s)} &
    \multicolumn{2}{c}{\textbf{Accuracy} (\%)} \\ 
    \cmidrule(lr){2-2} \cmidrule(lr){3-4} \cmidrule(lr){5-6}
    & (op/ms) & \textbf{Mean} & \textbf{p99} & \textbf{Bias} & \textbf{MRAE} \\
    \midrule
    
    \multicolumn{6}{l}{\textbf{Uniform}} \\
    \hspace{2mm} Sl-HLL            & 14 & 73.7 & 86.9 & 0.4 \(\pm\) 1.2 & \textbf{1.8} \\
    \hspace{2mm} St-HLL            & 26 & 37.2 & 52.2 & \textcolor{softred}{\textbf{1.2 \(\pm\) 1.2}} & 2.1 \\
    \hspace{2mm} \textbf{ArraySketch}     & & & & & \\
    \hspace{4mm} \(\llcorner\) Sl. Window & \textbf{138} & \textbf{7.3} & \textbf{40.8} & -0.8 \(\pm\) 1.3 & 2.1 \\
    \rowcolor{gray!8}\hspace{4mm} \(\llcorner\) Base Exp.  & 6985 & 0.2 & 1.8 & -- & -- \\
    \midrule

    \multicolumn{6}{l}{\textbf{Moderate} (25\% keys \(\rightarrow\) 80\% volume)} \\
    \hspace{2mm} Sl-HLL            & 14 & 71.1 & 84.2 & 0.3 \(\pm\) 1.6 & \textbf{1.9} \\
    \hspace{2mm} St-HLL               & 27 & 37.9 & 53.4 & \textcolor{softred}{\textbf{2.0 \(\pm\) 1.5}} & 2.5 \\
    \hspace{2mm} \textbf{ArraySketch}     & & & & & \\
    \hspace{4mm} \(\llcorner\) Sl. Window & \textbf{118} & \textbf{8.5} & \textbf{39.6} & -0.7 \(\pm\) 1.6 & 2.0 \\
    \rowcolor{gray!8}\hspace{4mm} \(\llcorner\) Base Exp.       & 6671 & 0.2 & 1.8 & -- & -- \\
    \midrule

    \multicolumn{6}{l}{\textbf{Heavy} (5\% keys \(\rightarrow\) 80\% volume)} \\
    \hspace{2mm} Sl-HLL             & 16 & 61.6 & 74.9 & -0.1 \(\pm\) 1.5 & \textbf{1.6} \\
    \hspace{2mm} St-HLL               & 27 & 38.0 & 54.3 & \textcolor{softred}{\textbf{3.7 \(\pm\) 1.5}} & 3.8 \\
    \hspace{2mm} \textbf{ArraySketch}     & & & & & \\
    \hspace{4mm} \(\llcorner\) Sl. Window & \textbf{77} & \textbf{13.1} & \textbf{38.0} & -0.8 \(\pm\) 1.4 & 1.9 \\
    \rowcolor{gray!8}\hspace{4mm} \(\llcorner\) Base Exp.       & 6209 & 0.2 & 1.7 & -- & -- \\
    \bottomrule
\end{tabular}
\end{table}

Results show our sketch can absorb large key imbalances. While extreme skew reduces peak throughput, due to a high density of active priorities forcing threshold re-evaluations, it remains up to \(3\times\) faster than the nearest baseline, and over \(5\times\) faster under uniform key distributions. Also, accuracy tightens slightly from \(2.11\%\) to \(1.86\%\). In contrast, heavy skew penalizes the orchestrated architecture of \textit{StaggeredHLL}, pushing its approximation error up to \(3.79\%\) and introducing notable bias (\(3.74\%\)). This highlights the operational risk of relying on time-bucketed approximations in the presence of unpredictable stream topologies.

\begin{table*}[t]
\centering
\caption{Cross-kernel Importance Sampling penalties: cells report MRAE | p99 Error (\%) along with the Relative Error Inflation (\(\Delta_{IS}\)). Diagonal elements represent queries aligned with the sketch's optimal structural decay, where the Importance Sampling penalty is zero.}
\label{tab:cross_kernel_matrix}
\renewcommand{\arraystretch}{1.2}
\setlength{\tabcolsep}{7.4pt}
\begin{tabular}{l ccccc}
    \toprule
    \multirow{2}{*}{\textbf{Sketch Configuration}} & \multicolumn{5}{c}{\textbf{Target Evaluation Kernel \(K(\tau)\)}} \\
    \cmidrule(l){2-6}
    & \textbf{Exponential} & \textbf{Linear Decay} & \textbf{Sliding Window} & \textbf{Lagged Window} & \textbf{Tiered Tracking} \\ 
    \midrule
    \textbf{Exp-Optimized} & 
        \cellcolor{gray!8} 1.86 | 5.56 \textcolor{darkgray}{\small (+0.0\%)} & 1.93 | 6.03 \textcolor{darkgray}{\small (+2.7\%)} & 2.26 | 6.79 \textcolor{darkgray}{\small (+6.1\%)} & 2.94 | 8.91 & 2.05 | 6.39 \\
    \textbf{Linear-Optimized} & 
        1.94 | 6.29 \textcolor{darkgray}{\small (+4.4\%)} & \cellcolor{gray!8} 1.88 | 5.83 \textcolor{darkgray}{\small (+0.0\%)} & 2.14 | 6.43 \textcolor{darkgray}{\small (+0.6\%)} & 3.06 | 9.46 & 1.98 | 6.25 \\
    \textbf{Window-Optimized} & 
        2.15 | 6.96 \textcolor{darkgray}{\small (+15.5\%)} & 1.90 | 6.14 \textcolor{darkgray}{\small (+1.1\%)} & \cellcolor{gray!8} 2.12 | 6.35 \textcolor{darkgray}{\small (+0.0\%)} & 3.23 | 10.11 & 2.00 | 6.55 \\
    \bottomrule
\end{tabular}
\end{table*}

\section{Statistical Evaluation}
\label{sec:stats-eval}

We next evaluate the statistical properties and quantization behaviors of our sketch. We begin validating the asymptotic variance approximations from Section~\ref{sec:problem_formulation}, using non-quantized state with $32$-bit floating-point weights. This isolates priority sampling variance from quantization artifacts, and we track simulated streams across linear, exponential, and sliding window kernels, which admit closed form variance representations relative to sketch capacity. We configure the decay $\lambda$ to the optimal rates derived in Appendix~\ref{app:derivations}.

Figure~\ref{fig:rse-validation} plots \textit{Relative Standard Error} (RSE) against sketch capacity $k$, in log-space. For simplicity and without loss of generalization, we evaluate capacities up to $k=128$, and observe alignment between empirical Monte Carlo trajectories (solid lines) and closed-form bounds (dashed lines). The sketch replicates theoretical scaling factors: \(1.0/\sqrt{k}\) (exponential), \(1.065/\sqrt{k}\) (linear), and \(1.24/\sqrt{k}\) (sliding window). At capacities approaching $k=128$, empirical RSE dips below theoretical limits because finite streams violate infinite-density assumptions; as \(k\) captures volume, recent arrivals exceed the threshold and are tracked with zero variance.

\begin{figure}[h!]
  \centering
  \includegraphics[width=\columnwidth]{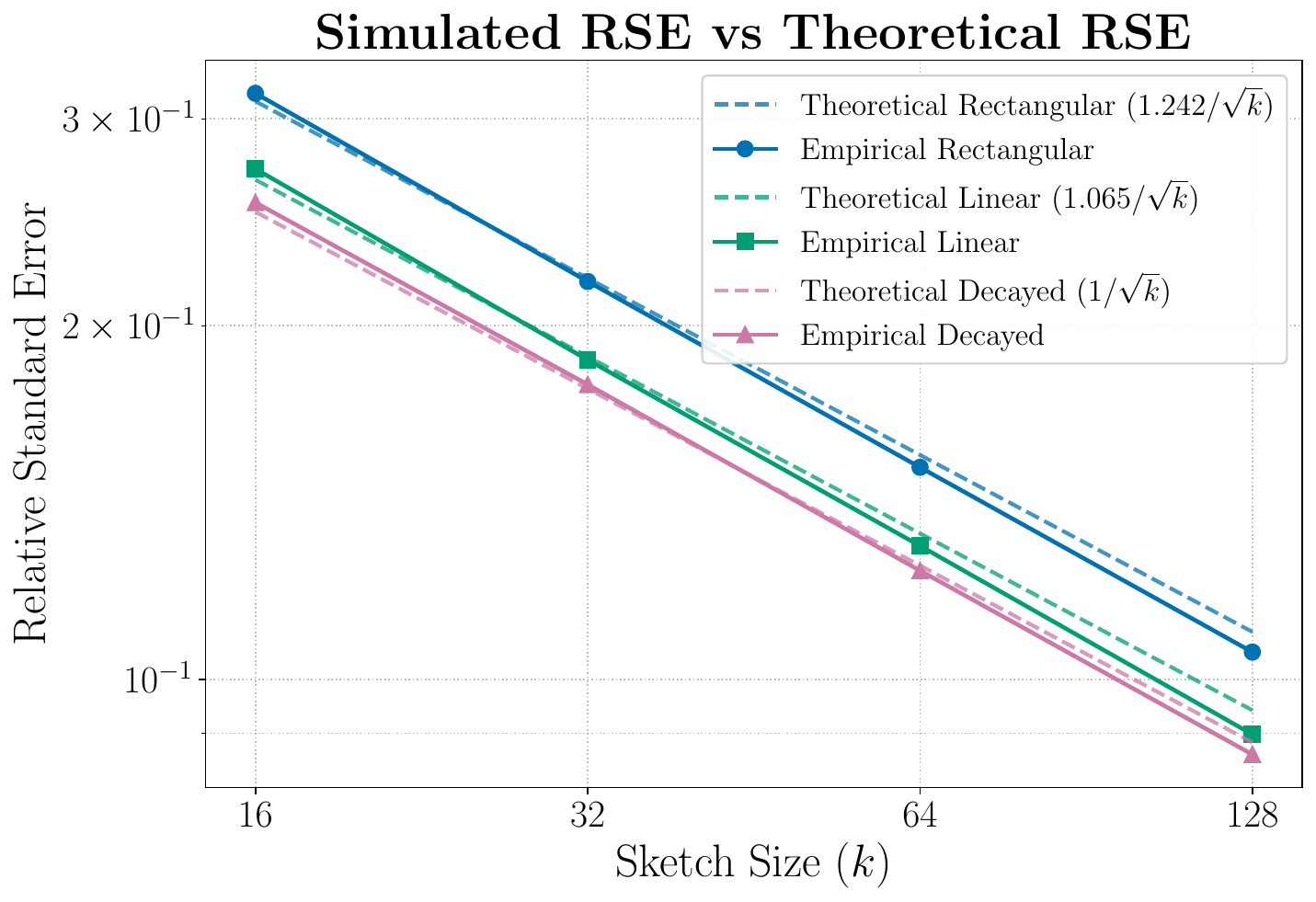}
  \caption{Empirical Relative Standard Error vs. theoretical asymptotic bounds, across query kernels with closed form solutions for the optimal decay rate $\lambda$. All rates are configured to the optimal variance-minimizing values.}
  \label{fig:rse-validation}
\end{figure}

\subsection{Cross-Kernel Evaluation}
\label{sec:cross-kernel}

In Section~\ref{sec:optimal_tuning}, we show that querying a kernel $K(\tau)$ whose optimal decay rate diverges from the structural base decay incurs an Importance Sampling (IS) variance penalty. To demonstrate this, we execute a Monte Carlo simulation over a non-quantized space, randomizing internal hash mechanics. We use a capacity of $k=2048$ to mirror the systems evaluation and ground empirical observations in theoretical \(O(1/\sqrt{k})\) asymptotes.

We deploy three independent reference sketches, calibrated to variance-minimizing rates \(\lambda^*\) shown in Table~\ref{tab:optimal_lambda}, and derived in Appendix~\ref{app:derivations}. We query each sketch across five aggregation profiles, and hold the ground-truth cardinality \(D_K(t)\) constant in a dense steady-state regime, while enforcing statistical equivalence around a baseline \textbf{sliding window} of size \(W\). Thus, we configure kernels such that their integrals equate to \(W\): setting a cutoff \(W_{lin} = 2W\) for \textbf{linear decay}, a decay rate of \(\beta = 1/W\) for \textbf{exponential decay}, a \textbf{lagged window} spanning \([0.5W, 1.5W]\), and a \textbf{tiered tracking} kernel halving weights at $0.5W$ and $1.5W$.

Table~\ref{tab:cross_kernel_matrix} reports the \textit{MRAE} and \textit{p99} errors, alongside Relative Error Inflation (\(\Delta_{IS}\)) to isolate the IS penalty relative to the matrix diagonal. The results highlight:
\begin{itemize}[label={-}, leftmargin=*]
    \item The \textbf{minimum error} for any target kernel occurs on the diagonal, where the structural decay aligns with the query.
    \item Off-diagonal evaluations confirm that \textbf{multiplexing queries} from a shared state is practical. For instance, querying a sliding window from a linear-optimized sketch inflates error by \(0.6\%\).
    \item A lagged window exhibits degradation (\(>2.9\%\) MRAE) because recent items consume sketch capacity despite bearing zero evaluation weight in a lag.
\end{itemize}
Overall, maintaining errors bounded near $2-3\%$ across diverse kernels confirms that a unified data structure can deliver acceptable accuracy for useful production systems. Also, the theoretical priority sampling error scales with \(1/\sqrt{2048} \approx 2.21\%\), which syncs to an approximate MRAE of \(0.8 \times \sigma\) under a Gaussian assumption of error distributions. Simulation artifacts considered, this aligns with baselines of \(\sim 1.77\%\) (Exponential), \(\sim 1.88\%\) (Linear), and \(\sim 2.20\%\) (Sliding Window), validating closed-form variance bounds.

\begin{figure*}[t]
  \centering
  \includegraphics[width=0.495\textwidth]{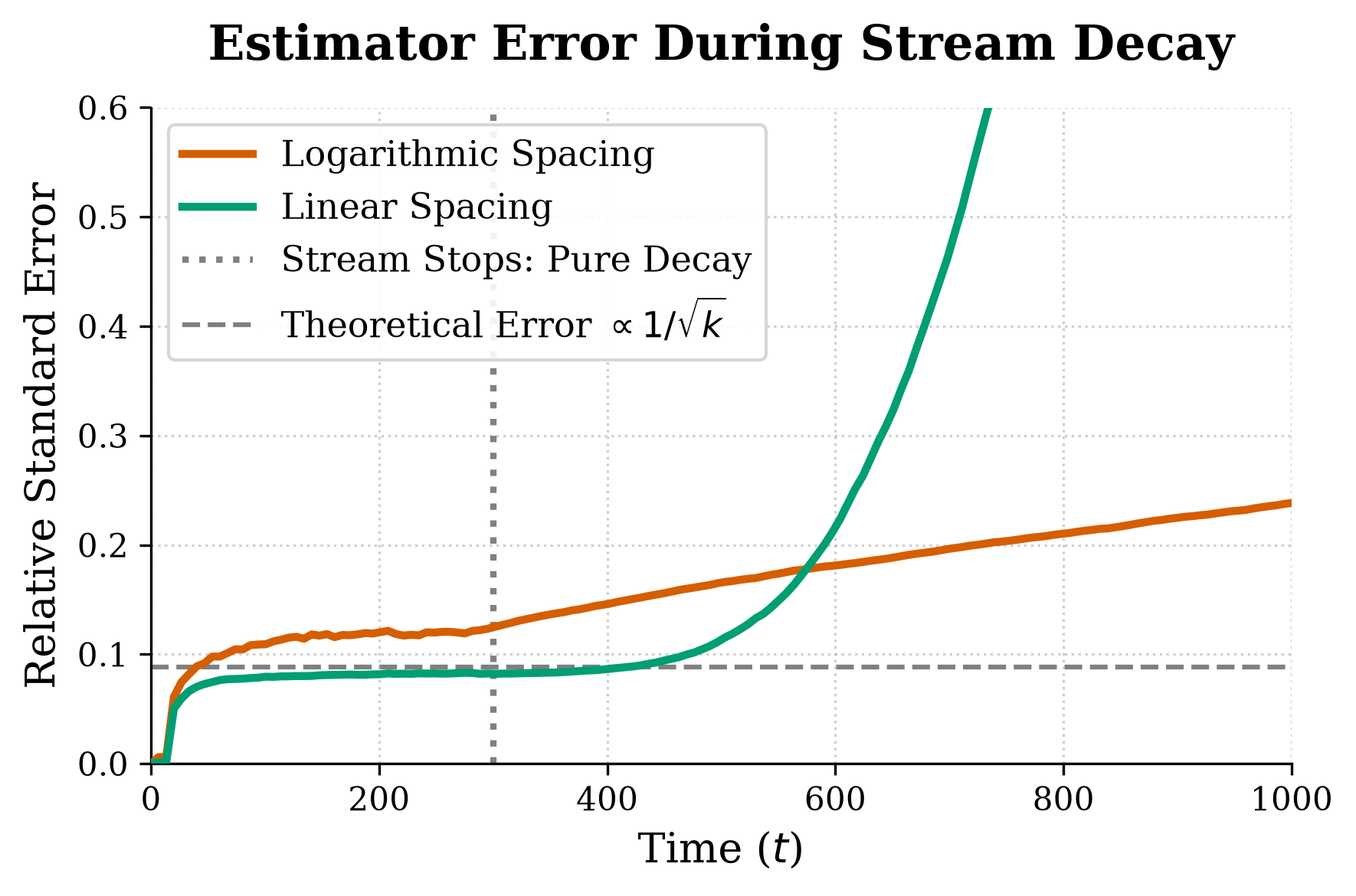}
  \includegraphics[width=0.495\textwidth]{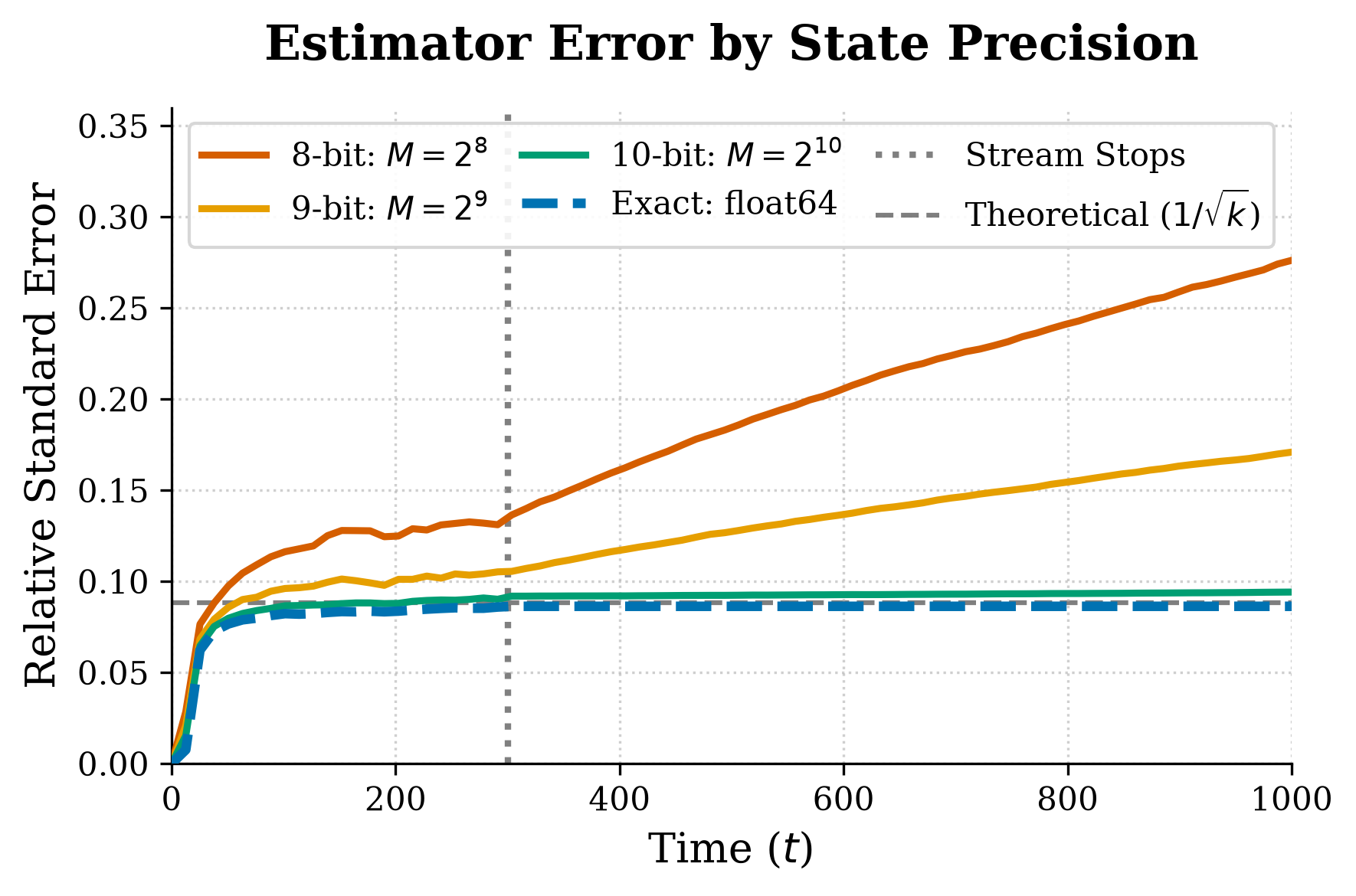}
  \caption{Impact of stochastic state quantization on \textit{Relative Standard Error}, for a low-capacity sketch ($k=128$). Left: Linear spacing causes relative variance to explode as item weights decay toward zero, while logarithmic spacing bounds relative noise. Right: Error relative to quantization precision under logarithmic spacing, showing that $M=1024$ levels are sufficient for a negligible quantization error.}
  \label{fig:quantization-eval}
\end{figure*}

\subsection{Quantization Strategies}
Section~\ref{sec:implementation} established that total estimator variance splits into Priority Variance and Quantization Noise:
\[
\text{Var}(\hat{D}_K) = \mathbb{E}_{\tilde{w}}\left[\text{Var}_U(\hat{D}_K \mid \{\tilde{w}_c\})\right] + \sum_{c \in \mathcal{V}(t)} \text{Var}_{\tilde{w}}\left( K(\tilde{\tau}_c) \right).
\]
In Appendix~\ref{app:quantization}, we further learn that quantization noise of the kernel contribution depends on the \textit{relative} variance of rounded weights, i.e.
$$\text{Var}_{\tilde{w}}\big( K(\tilde{\tau}_c) \big) \approx \frac{K'(\tau_c)^2}{\lambda^2} \cdot \frac{\text{Var}(\tilde{w}_c)}{w_c^2}.$$
Thus:
\begin{itemize}[label={-}, leftmargin=*]
    \item Under \textbf{linear spacing} absolute variance $\text{Var}(\tilde{w}_c)$ is fixed, and quantization noise explodes as weights shrink: $\text{Var}(\hat{D}_K) \propto 1 / w_c^2$.
    \item Instead, \textbf{logarithmic spacing} enforces a proportional bound at all scales: $\text{Var}(\tilde{w}_c) / w^2_c \le \epsilon^2$.
\end{itemize}

Figure~\ref{fig:quantization-eval} (left) isolates this via Monte Carlo simulation (sketch capacity $k=128$, $1$-byte quantization, $M=256$ levels). We track an exponentially decayed stream that stops abruptly, forcing all weights to decay toward zero. Comparing the \textit{Relative Standard Error} of both strategies:
\begin{itemize}[label={-}, leftmargin=*]
    \item While the stream is \textbf{active}, linear spacing aligns with the theoretical FP$64$ error bound. Yet, logarithmic spacing exhibits a higher quantization floor since its bins are widest near $1.0$.
    \item When arrivals \textbf{cease}, linear spacing fails to maintain relative precision, and its estimator variance explodes due to division by infinitesimally small weights. On the other hand, logarithmic spacing degrades gradually.
\end{itemize}

\paragraph{Quantization Precision and Estimator Bias}
Finally, we isolate the precision penalty of state compression. Because quantization noise is additive, reducing discrete levels widens logarithmic bins and increases rounding penalties. In Figure~\ref{fig:quantization-eval} (right), we plot \textit{RSE} during the sudden-decay scenario across $8$, $9$, and $10$-bit quantizations. While $8$-bit precision (\(M=256\)) introduces observable variance above the theoretical \(1/\sqrt{k}\) limit, expanding to $10$ bits (\(M=1024\)) shrinks rounding noise until it is absorbed by natural priority sampling variance. This $10$-bit trajectory is close to the non-quantized FP32 baseline, confirming temporal dynamics can be heavily compressed without statistical penalty.

\section{Conclusion}

In this paper, we have shown that it is possible to track temporal cardinality without resorting to complex structural workarounds, by projecting stream events into a continuous, memoryless priority space driven by an exponentially decayed base weight. We have thus introduced a continuous streaming sketch with a bounded state, capable of natively tracking distinct cardinality over a broad class of tail-compatible temporal kernels, including but not limited to hard sliding windows.

\paragraph{Discussion}
Our decayed sketch decouples the target aggregation from the internal maintenance of the data structure. Unlike prior art, the design avoids dense value-retaining metadata, discrete time-bucketed architectures, or complex synchronization overheads. By compressing continuous temporal dynamics into a low-bit fractional state, our cache-local primitive array architecture operates in-place without Garbage Collection overheads. This yields an operational simplification that preserves exact, lossless mergeability while delivering up to $5\times$ higher throughput and consuming less memory than popular baselines.

However, the process introduces statistical trade-offs. Since the estimator relies on Importance Sampling, querying kernels that diverge significantly from the base exponential decay incurs a variance penalty. Yet, as demonstrated empirically, multiplexing concurrent queries with similar operational half-lives introduces tolerable error. To track fundamentally divergent temporal profiles, a small ensemble of sketches tuned to a range of decay regimes \(\lambda\) is practically required. Additionally, mapping time-decay to a hardware-friendly budget (e.g., a packed $10$-bit array) can introduce variance as items recursively decay. Finally, because eviction in our sketch is capacity-driven, sudden bursts of unique items can accelerate the eviction of historical data, temporarily degrading resolution of long-tail historical queries.

\bibliographystyle{ACM-Reference-Format}
\bibliography{bibliography}

\appendix

\section{Unbiasedness and Variance Bounds}
\label{app:priority_sampling}

Following from priority sampling results in~\cite{duffield2007priority, daliri2024simple}, let
$$U_{\setminus c} = \{U_i \mid i \in \mathcal{V}(t), i \neq c\}$$
denote the set of uniform random variables for all items except $c$. We define the \textit{leave-one-out} threshold $\theta_{\setminus c}(t)$ as the $k$-th largest priority among items in $\mathcal{V}(t) \setminus \{c\}$. Because $\theta_{\setminus c}(t)$ depends only on $U_{\setminus c}$, it is independent of $h(c)$.

By definition, item $c$ is retained in $\mathcal{A}(t)$ iff its priority exceeds the threshold among competing items:
\[
c \in \mathcal{A}(t) \iff q_c(t) > \theta_{\setminus c}(t).
\]
We note that $\theta_{\setminus c}(t) \equiv \theta(t)$, i.e. a leave-one-out threshold equals the global threshold. If item $c$ is retained, its priority ranks among the top-$k$ globally; if removed, the global $(k+1)$-th item shifts up to become the $k$-th largest in the set. 

Thus, we define an item-level estimator:
\[
Y_c = \mathbb{I}\big(q_c(t) > \theta_{\setminus c}(t)\big) \cdot \frac{K(\tau_c(t))}{\min\left(1, \frac{w_c(t)}{\theta_{\setminus c}(t)}\right)},
\]
s.t. the total distinct cardinality estimator is given by
$$\hat{D}_K(t) = \sum_{c\in \mathcal{V}(t)} Y_c,$$
summed across the full set of observed items in $\mathcal{V}(t)$.

\subsection{Exact Unbiasedness}

Conditioning on the independent threshold $\theta_{\setminus c}(t)$ yields:
\begin{align*}
    \mathbb{E}\big[Y_c \mid \theta_{\setminus c}\big] = P\Big(h(c) < \frac{w_c(t)}{\theta_{\setminus c}(t)} \;\Big|\; \theta_{\setminus c}\Big) \cdot \frac{K(\tau_c(t))}{\min\left(1, \frac{w_c(t)}{\theta_{\setminus c}(t)}\right)} = K(\tau_c(t)).
\end{align*}
By the Law of Total Expectation, it further holds
$$\mathbb{E}[Y_c] = \mathbb{E}[\mathbb{E}\big[Y_c \mid \theta_{\setminus c}\big]] = K(\tau_c(t)),$$
and since the expectation of a sum is the sum of expectations:
\[
\mathbb{E}\big[\hat{D}_K(t)\big] = \sum_{c\in\mathcal{V}(t)} \mathbb{E}[Y_c] = \sum_{c\in\mathcal{V}(t)} K(\tau_c(t)) = D_K(t),
\]
proving that the generalized kernel estimator is unbiased across all historical events.

\subsection{Variance Derivation}
Item-level estimators are pairwise uncorrelated~\cite{daliri2024simple}, s.t.
$$\mathbb{E}[Y_c Y_j] = \mathbb{E}[Y_c]\mathbb{E}[Y_j],$$
and total sketch variance equals the sum of the individual item variances:
$$\text{Var}(\hat{D}_K(t)) = \sum_{c\in \mathcal{V}(t)} \text{Var}(Y_c).$$ 

To derive the variance contribution of a single item, we first evaluate its second conditional moment:
\begin{align*}
    \mathbb{E}\big[Y_c^2 \mid \theta_{\setminus c}\big] = K(\tau_c(t))^2 \cdot \max\left(1, \frac{\theta_{\setminus c}(t)}{w_c(t)}\right).
\end{align*}
By the Law of Total Expectation, it holds:
\begin{align*}
    \mathbb{E}[Y_c^2] = \mathbb{E}\left[\mathbb{E}\big[Y_c^2 \mid \theta_{\setminus c}\big]\right] = K(\tau_c(t))^2 \, \mathbb{E}\left[ \max\left(1, \frac{\theta_{\setminus c}(t)}{w_c(t)}\right) \right].
\end{align*}
Finally, noting that $\mathbb{E}[Y_c] = K(\tau_c(t))$, we derive a formulation for total sketch variance:
\begin{align}
    \text{Var}(\hat{D}_K(t)) = \sum_{c\in \mathcal{V}(t)} K(\tau_c(t))^2 \, \mathbb{E}\left[ \max\left(0, \frac{\theta_{\setminus c}(t)}{w_c(t)} - 1\right) \right].
    \label{eq:app+variance}
\end{align}

\subsection{Finite-Sample Bound}

Let $D_w(t) = \sum_{j \in \mathcal{V}(t)} w_j(t)$ denote the sum of base structural weights. This is equivalent to a sketch query using exponential decay, s.t. $K(\tau_c) = w_c(t)$, and evaluating our estimator for this target yields:
\[
\hat{D}_w(t) = \sum_{j \in \mathcal{A}(t)} \max\big(w_j(t), \theta(t)\big) \ge \sum_{j \in \mathcal{A}(t)} \theta(t) = k \theta(t).
\]
Taking expectations on both sides:
\[
D_w(t) \ge k \mathbb{E}[\theta(t)] \implies \mathbb{E}[\theta(t)] \le \frac{D_w(t)}{k}.
\]

Applying this logic to the subset $\mathcal{V}(t) \setminus \{c\}$ yields:
\[
\mathbb{E}[\theta_{\setminus c}(t)] \le \frac{\sum_{j \neq c} w_j(t)}{k-1} \le \frac{D_w(t)}{k-1}.
\]
Because $\max(0, x - 1) \le x$, we substitute this threshold expectation into the variance formulation in Equation~\eqref{eq:app+variance}, which delivers an upper bound on total sketch variance:
\begin{align*}
    \text{Var}\big(\hat{D}_K(t)\big) \le \frac{D_w(t)}{k-1} \sum_{c \in \mathcal{V}(t)} \frac{K\big(\tau_c(t)\big)^2}{w_c(t)},
\end{align*}
for $k\geq 2$. This bound guarantees stability across all tail-compatible kernels.

\subsection{Asymptotic Approximation}

In streaming environments, accumulated weight will exceed sketch capacity, s.t. $D_w(t) \gg k$. Here, the volume of independent uniform draws causes the individual leave-one-out thresholds $\theta_{\setminus c}(t)$ to concentrate around a deterministic shared boundary $\theta(t)$.

Asymptotically, $\theta(t)$ behaves as a constant, s.t.
\begin{itemize}
    \item Items satisfying $w_c(t) \ge \theta(t)$ are sampled with probability $1$, contributing no variance.
    \item For most items in the probabilistic tail ($w_c(t) < \theta(t)$), variance resolves to positive values: $\frac{\theta(t)}{w_c(t)} - 1$.
\end{itemize}
Therefore, substituting a common boundary into Equation~\eqref{eq:app+variance} and summing across this tail yields:
\[
\text{Var}\big(\hat{D}_K(t) \mid \theta\big) \approx \sum_{\substack{c \in \mathcal{V}(t) \\ w_c(t) < \theta(t)}} \left( \frac{\theta(t)}{w_c(t)} - 1 \right) K\big(\tau_c(t)\big)^2.
\]

\section{Derivation of Optimal Decay Rates}
\label{app:derivations}

We minimize the variance in Equation~\eqref{eq:variance} in its asymptotic regime, assuming a stable arrival rate $\nu$ of novel elements. We operate under a worst-case open population setting, with an infinite-tail for one-off items.

\paragraph{Approximating the Threshold $\theta$}
In the sketch, an item is retained if its priority exceeds the threshold, i.e. $$q_c = \frac{w_c}{h(c)} > \theta.$$ For most items residing in the probabilistic tail ($w_c < \theta$), inclusion probabilities evaluate to $p_c = w_c/\theta$.

Because the sketch maintains a fixed capacity of $k$ items, the sum of inclusion probabilities in the stream evaluates in expectation to $k$. Therefore:
\[
\sum_{c \in \mathcal{V}} p_c \approx \sum_{c \in \mathcal{V}} \frac{w_c}{\theta} = k \quad \implies \quad \theta = \frac{1}{k} \sum_{c \in \mathcal{V}} w_c,
\]
i.e. the threshold $\theta$ may be factored out of the summation, as a function of the total structural weight in the stream.

Under a steady influx of novel elements, the placement of unique items is uniform across the temporal continuum. Thus, the expected number of items inside any infinitesimal slice is $\nu \, d\tau$. Each of these items carries a decayed structural weight of $e^{-\lambda \tau}$. Thus, to derive the total expected weight across all items in the stream, we integrate over the infinite history of the stream:
\[
\mathbb{E}\left[\sum_{c \in \mathcal{V}} w_c\right] = \int_0^\infty \nu \cdot e^{-\lambda \tau} \, d\tau = \nu \left[ -\frac{1}{\lambda} e^{-\lambda \tau} \right]_0^\infty = \frac{\nu}{\lambda}.
\]
Substituting this into the threshold equation yields a continuous, closed-form approximation for the dynamic boundary:
\[
\theta \approx \frac{\nu}{k \lambda}.
\]

\paragraph{Continuous Variance Objective}
Assuming the sketch operates in the dense regime, $w_c(t) \ll \theta(t)$ for most of the tail, and we approximate $$\left(\frac{\theta}{w_c} - 1\right) \approx \frac{\theta}{w_c}.$$
Thus, we may approximate the discrete variance sum in Equation~\eqref{eq:variance} with a continuous integral: 
\[
\text{Var}\big(\hat{D}_K(t) \mid \theta\big) \approx \int_0^\infty \nu \left( \frac{\theta}{e^{-\lambda \tau}} \right) K(\tau)^2 \, d\tau.
\]
Substituting the approximation for $\theta$, it resolves to:
\[
\text{Var}\big(\hat{D}_K(t) \mid \theta\big) \approx \frac{\nu^2}{k} \left[ \frac{1}{\lambda} \int_0^\infty K(\tau)^2 e^{\lambda \tau} \, d\tau \right].
\]
For total sketch variance to remain finite under an open-population model, this integral must converge, and any valid query kernel $K(\tau)$ must be \textit{tail-compatible} with respect to the inverse structural weight. Then, in order to minimize the estimator's variance for a given kernel $K$, we can derive the decay rate $\lambda$ that minimizes the objective integral
$$J(\lambda) = \frac{1}{\lambda} \int_0^\infty K(\tau)^2 e^{\lambda \tau} d\tau.$$

\subsection{Exponential Decay}
For $K(\tau) = \exp(-\beta \tau)$, the kernel is square integrable for any $\lambda < 2\beta$. The true decayed cardinality under the uniform density assumption evaluates to $$D_K(t) = \nu \int_0^\infty \exp(-\beta \tau) \, d\tau = \nu/\beta.$$
The objective integral is:
\[
J(\lambda) = \frac{1}{\lambda} \int_0^\infty e^{-2\beta \tau} e^{\lambda \tau} \, d\tau = \frac{1}{\lambda(2\beta - \lambda)}.
\]
which is minimized at $\lambda = \beta$, and yields
$$\text{Var}\big(\hat{D}_K(t) \mid \theta\big) \approx \frac{\nu^2}{k \beta^2} = \frac{D_K(t)^2}{k}.$$
When tracking an exponential decay, setting the structural rate to match the target aggregation rate eliminates the Importance Sampling variance inflation.

\subsection{Hard Sliding Window}
For a sliding window of size $W$, the kernel naturally truncates to zero at $W$. Because the integration domain is finite, it is trivially square integrable for any $\lambda > 0$. The true decayed cardinality evaluates to $$D_K(t) = \nu \int_0^\infty \mathbb{I}(\tau < W) \, d\tau =\nu W.$$
The objective integral truncates at $W$:
\[
J(\lambda) = \frac{1}{\lambda} \int_0^W e^{\lambda \tau} \, d\tau = \frac{e^{\lambda W} - 1}{\lambda^2}.
\]
which delivers a local minimum at $\lambda \approx 1.5936 / W$, and yields
$$\text{Var}\big(\hat{D}_K(t) \mid \theta\big) \approx 1.544 \frac{\nu^2 W^2}{k} = 1.544 \frac{D_K(t)^2}{k}.$$

\subsection{Linear Decay}
For a linear decay kernel, the support is strictly finite $[0, W]$, and is trivially square integrable for any $\lambda > 0$. The true cardinality evaluates to $$D_K(t) = \nu \int_0^\infty \max(0, 1 - \tau/W) \, d\tau =\nu W/2.$$
The truncated integral for $$J(\lambda) = \frac{1}{\lambda} \int_0^W \left(1 - \frac{\tau}{W}\right)^2 e^{\lambda \tau} \, d\tau$$ evaluates via integration by parts, noting:
\[
J(\lambda) = \left[ \frac{1}{\lambda^2} \left(1 - \frac{\tau}{W}\right)^2 e^{\lambda \tau} \right]_0^W + \frac{2}{\lambda^2 W} \int_0^W \left(1 - \frac{\tau}{W}\right) e^{\lambda \tau} \, d\tau.
\]

Applying integration by parts a second time to the remaining integral, gives:
\begin{align*}
J(\lambda) &= -\frac{1}{\lambda^2} + \frac{2}{\lambda^2 W} \left( \left[ \frac{1}{\lambda} \left(1 - \frac{\tau}{W}\right) e^{\lambda \tau} \right]_0^W + \frac{1}{\lambda W} \int_0^W e^{\lambda \tau} \, d\tau \right) \\
&= -\frac{1}{\lambda^2} - \frac{2}{\lambda^3 W} + \frac{2}{\lambda^4 W^2} \left( e^{\lambda W} - 1 \right).
\end{align*}

By factoring out $2 / \lambda^4 W^2$ from all terms, we recover the final closed-form expression:
\[
J(\lambda) = \frac{2}{\lambda^4 W^2} \left( e^{\lambda W} - 1 - \frac{(\lambda W)^2}{2} - \lambda W \right).
\]
which delivers a local minimum at $\lambda \approx 2.6884 / W $, and yields
\[
\text{Var}\big(\hat{D}_K(t) \mid \theta\big) \approx \frac{\nu^2}{k} (0.2836 \, W^2) \approx 1.134 \frac{D_K(t)^2}{k}.
\]

\subsection{Lagged Sliding Window}
For a lagged window between ages $W_1$ and $W_2$, the finite support domain $[W_1, W_2]$ ensures square integrability for any $\lambda > 0$. The true cardinality evaluates to:
$$D_K(t) = \nu \int_0^\infty \mathbb{I}(W_1 \le \tau < W_2) \, d\tau = \nu(W_2 - W_1).$$
The objective integral is bounded by:
\[
J(\lambda) = \frac{1}{\lambda} \int_{W_1}^{W_2} e^{\lambda \tau} \, d\tau = \frac{e^{\lambda W_2} - e^{\lambda W_1}}{\lambda^2}.
\]
The objective does not have a closed-form solution to the minima, and must be derived numerically as a root-finding solution to
\[
e^{\lambda(W_2-W_1)}(\lambda W_2-2) = \lambda W_1-2.
\]
under the constraint $\frac{1}{W_2}<\lambda<\frac{1}{W_1}$.

To generalize the solution, we may define a window boundary ratio $r = W_1 / W_2 \in [0, 1)$ and substitute $x = \lambda W_2$, s.t.
\[
x (e^x - r e^{rx}) - 2(e^x - e^{rx}) = 0.
\]

Thus, the root relies entirely on the geometric ratio of window boundaries, and yields
$$J(\lambda^*) = W_2^2 \frac{e^{x^*} - e^{r x^*}}{(x^*)^2}.$$ 
This implies an asymptotic variance which evaluates to:
\[
\text{Var}\big(\hat{D}_K(t) \mid \theta\big) \approx \left[ \frac{1}{(1-r)^2} \frac{e^{x^*} - e^{rx^*}}{(x^*)^2} \right] \frac{D_K(t)^2}{k}.
\]

\subsection{Infinite Horizon}
For an unbounded target, the true cardinality grows indefinitely with time. Evaluating the objective integral yields:
\[
J(\lambda) = \frac{1}{\lambda} \int_0^\infty e^{\lambda \tau} \, d\tau,
\]
which diverges to infinity for any $\lambda > 0$. Thus, to compute static cardinality without unbounded variance inflation, the decay rate must strictly approach zero, i.e. $\lambda \to 0^+$.

The expected sum of inclusion probabilities simplifies to $$\sum_{c \in \mathcal{V}(t)} (1 / \theta) = k,$$
with a threshold of $\theta \approx D_K(t) / k$. Substituting $w_c(t) = 1$ in the variance sum in Equation~\eqref{eq:variance} yields:
\[
\text{Var}\big(\hat{D}_K(t) \mid \theta\big) \approx \sum_{c \in \mathcal{V}(t)} \left( \theta - 1 \right) = D_K(t) \left( \frac{D_K(t)}{k} - 1 \right).
\]
In asymptotic large-cardinality regime where $D_K(t) \gg k$, variance is dominated by square contributions, s.t.
\[
\text{Var}\big(\hat{D}_K(t) \mid \theta\big) \approx \frac{D_K(t)^2}{k}.
\]

\section{Stochastic Quantization}
\label{app:quantization}

We assess the statistical impact of projecting continuous exponential weights into a discrete domain. By the Law of Total Variance, substituting quantized weights into the estimator introduces a secondary additive variance component:
\[
\text{Var}(\hat{D}_K) = \underbrace{\mathbb{E}_{\tilde{w}}\left[\text{Var}_U(\hat{D}_K \mid \{\tilde{w}_c\})\right]}_{\text{Priority Variance}} + \underbrace{\sum_{c \in \mathcal{V}(t)} \text{Var}_{\tilde{w}}\left( K(\tilde{\tau}_c) \right)}_{\text{Quantization Noise}},
\]
where $\tilde{\tau}_c = -\ln(\tilde{w}_c)/\lambda$, and since stochastic rounding is independent across items.

To determine the quantization noise for continuously differentiable (smooth) kernels, we start with a first-order Taylor expansion around a weight's expectation $\mathbb{E}[\tilde{w}_c] = w_c$, i.e.
\[
f(\tilde{w}_c) \approx f(w_c) + f'(w_c)(\tilde{w}_c - w_c) \ \text{for} \ f(w_c) = K\left(\frac{-\ln w_c}{\lambda}\right).
\]
Applying the variance operator to both sides, and noting that $f(w_c)$ is a deterministic constant, we obtain:
\begin{equation}
\text{Var}_{\tilde{w}}\left( K(\tilde{\tau}_c) \right) \approx \left[ \frac{\partial K}{\partial w_c} \right]^2 \text{Var}(\tilde{w}_c) = \frac{K'(\tau_c)^2}{\lambda^2 w_c^2} \text{Var}(\tilde{w}_c).
\label{eq:kernel-expansion}
\end{equation}

\subsection{Bounding Cumulative Variance}

Noise introduced by quantized items is inversely proportional to squared weights $w_c^2$, which decay toward zero. To shrink quantization variance proportionally, we constrain \textit{relative variance} in each rounding step $Q(x) \coloneq \text{Quantize}(x)$, s.t.
\[
\text{Var}\left(Q(x)\right) \le \epsilon^2 x^2
\]

\paragraph{Optimal Spacing}
Under stochastic rounding within any interval $[l_i, l_{i+1})$, variance is maximized at the midpoint, and
$$\text{Var}(\tilde{w}_c) \le \frac{1}{4}(l_{i+1} - l_i)^2.$$
To ensure a relative constraint holds across the interval, we worst-case evaluate it at its lower bound $w_c \approx l_i$:
\[
\frac{1}{4}(l_{i+1} - l_i)^2 \approx \epsilon^2 l_i^2 \implies \frac{l_{i+1} - l_i}{l_i} \approx 2\epsilon \implies \frac{l_{i+1}}{l_i} = 1 + 2\epsilon,
\]
which shows we can maintain a bound relative error by discretizing quantization levels under a \textbf{geometric progression} with constant ratio $1 + 2\epsilon$.

\paragraph{Recursive Accumulation}
Under sequential in-place decay and recursive rounding, each time-inhomogeneous update step yields
$$\tilde{w}_n = Q(\tilde{w}_{n-1} e^{-\lambda \Delta t_n}),$$
where $\Delta t_n = t_n - t_{n-1}$ denotes an arbitrary, irregular interval between sketch updates. By the law of Total Variance:
\begin{align*}
    \text{Var}(\tilde{w}_n) &= \mathbb{E}\left[\text{Var}_Q(\tilde{w}_{n-1} e^{-\lambda \Delta t_n})\right] + \text{Var}(\mathbb{E}[\tilde{w}_n \mid \tilde{w}_{n-1}])
\end{align*}
Thus, 
\begin{align*}
    \text{Var}(\tilde{w}_n) &\le \epsilon^2 e^{-2\lambda \Delta t_n} \mathbb{E}[\tilde{w}_{n-1}^2] + e^{-2 \lambda \Delta t_n} \text{Var}(\tilde{w}_{n-1}) \\
    &= \epsilon^2 e^{-2\lambda \Delta t_n} w_{n-1}^2 + (1 + \epsilon^2) e^{-2\lambda \Delta t_n} \text{Var}(\tilde{w}_{n-1}).
\end{align*}
Noting that, $e^{-2\lambda \Delta t_n} w_{n-1}^2 = w_n^2$, we can divide both sides of the above inequality by $w_n^2$ to express relative variance as a recursive bound:
\[
    R_n \le \epsilon^2 + (1+\epsilon^2) R_{n-1}.
\]
where $R_n = \text{Var}(\tilde{w}_n)/w_n^2$.

Next, let $N_c$ denote the number of times item $c$ has been sequentially decayed and rounded since its latest arrival, irrespective of timestamps. We can then unroll the geometric series:
\[
    R_{N_c} \le \epsilon^2 \sum_{i=0}^{N_c-1} (1+\epsilon^2)^i = (1+\epsilon^2)^{N_c} - 1,
\]
where $R_0 = 0$. Then, even with a low quantization allocation ($M\geq256$ levels) anchored to a minimum weight of $10^{-8}$, the bias scaling factor is $\epsilon^2 \approx 0.0014$, empirically negligible, so the first-order Taylor approximation holds tightly:
$$(1+\epsilon^2)^{N_c} \approx 1 + N_c \epsilon^2$$
Thus, the accumulated variance resolves to:
\[
    \text{Var}(\tilde{w}_c) \lesssim N_c \epsilon^2 w_c^2,
\]
which decreases relative to true weights, providing numerical stability in the decayed tail boundary. Importantly, because stochastic rounding operates as a martingale, its expected drift is zero. While lazy decay allows $N_c$ to grow over time before an item is discarded, the geometric constraint prevents runaway relative variance.

Finally, substituting this inequality back into the kernel expansion in Equation~\eqref{eq:kernel-expansion} shows that geometric spacing cancels out tail boundary volatility:
\[
\text{Var}_{\tilde{w}}\left( K(\tilde{\tau}_c) \right) \lesssim \frac{N_c \epsilon^2}{\lambda^2} K'(\tau_c)^2.
\]

\subsection{Estimator Bias}

For continuously differentiable kernels, we explore the bias introduced by quantization by applying a second-order Taylor expansion to the expected kernel value around a weight’s true value:
\[
\mathbb{E}_{\tilde{w}} \left[ K(\tilde{\tau}_c) \right] \approx K(\tau_c) + \frac{K''(\tau_c) + \lambda K'(\tau_c)}{2\lambda^2 w_c^2}\text{Var}(\tilde{w}_c),
\]
which follows by noting that:
\begin{itemize}[label={-}, leftmargin=*]
    \item Stochastic rounding is unbiased, i.e. $\mathbb{E}[\tilde{w}_c - w_c] = 0$, and
    \item The second derivative of the composite function evaluates to $$\frac{d^2K(\tau_c)}{dw^2_c} = \frac{K''(\tau_c) + \lambda K'(\tau_c)}{\lambda^2 w_c^2}.$$
\end{itemize}
Thus, summing both sides of the Taylor expansion over observed items in a stream $\mathcal{V}(t)$ yields an approximation for the total estimator bias:
$$\mathbb{E}[\hat{D}_K(t)] - D_K(t) \approx \sum_{c \in \mathcal{V}(t)} \frac{K''(\tau_c) + \lambda K'(\tau_c)}{2\lambda^2 w_c^2} \text{Var}(\tilde{w}_c).$$
Substituting the cumulative relative variance constraint under geometric level spacing, we set an upper bound on the magnitude of the approximation:
$$\left\vert \mathbb{E}[\hat{D}_K(t)] - D_K(t) \right\vert \lessapprox \frac{\epsilon^2}{2 \lambda^2} \sum_{c \in \mathcal{V}(t)} N_c \Psi_c,$$
where $\Psi_c = \big\vert K''(\tau_c) + \lambda K'(\tau_c) \big\vert$. That is, worst-case bias scales proportionally with $O(\epsilon^2)$. 

Again, a standard low-bit allocation ($M\approx256$ levels) anchored to a minimum weight of $l_1=10^{-8}$, yields $\epsilon \approx 0.0375$, and the bias scaling factor is $\epsilon^2 \approx 0.0014$, which remains empirically negligible in practice. Finally, we note that truncating weights below $l_1$ introduces a bias bounded by $l_1$. Since the sketch holds at most $k$ active items, a worst-case truncation bias is bounded by $k \cdot l_1 < 0.0001$, for standard sketch capacities $k$ in the order of $10^3$ to $10^4$.

\paragraph{Discontinuous Kernels}
For non-smooth kernels, such as hard sliding windows or step-wise functions, quantization introduces a temporal jitter to the recovered age $\tilde{\tau}_c$, proportional to $\epsilon$, because relative error is geometrically bounded by $\epsilon$. This affects the inclusion probability of items on the infinitesimal boundary, and is negligible.

\end{document}